\documentclass[a4paper,11pt]{article}
\usepackage[utf8]{inputenc}
\usepackage{jcappub} 
\usepackage{lineno}
\usepackage{siunitx}
\DeclareSIUnit\hMpc{\ensuremath{\mathit{h}^{-1}\,\mathrm{Mpc}}}
\DeclareSIUnit\hMsun{\ensuremath{\mathit{h}^{-1}\,\mathrm{M}_{\odot}}}
\usepackage{booktabs}
\usepackage{subcaption}
\usepackage[T1]{fontenc} 
\usepackage[dvipsnames]{xcolor}

\title{Augmenting CosmoGridV1 \emph{N}-Body Simulations with Low-Mass Halos for 21\,cm Intensity Mapping}

\author[a]{Pascal Hitz,}
\author[a,b]{John Hennig,}
\author[a]{Jozef Bucko,}
\author[a]{Devin Crichton,}
\author[a]{Alexandre Refregier}
\affiliation[a]{Institute for Particle Physics and Astrophysics, ETH Zurich, 8093 Zurich, Switzerland}
\affiliation[b]{Scientific IT Services, ETH Zurich, 8092 Zurich, Switzerland}

\emailAdd{hitzpa@phys.ethz.ch}

\abstract{
Post-reionisation \qty{21}{\cm} intensity mapping is a promising cosmological probe that efficiently maps large-scale structure. Cross-correlations with other probes can mitigate foreground contamination and instrumental systematics, facilitating signal detection, and can improve joint cosmological constraints. Interpreting these cross-correlations requires simulations in which the tracers share a common density field. We connect our previously presented halo-model-based \qty{21}{\cm} simulations to \textsc{CosmoGridV1}, a large \emph{N}-body simulation suite that samples the $w$CDM parameter space and provides full-sky tomographic Stage-III maps of galaxy clustering and weak lensing, including intrinsic alignment contamination. Its minimum resolved halo mass is roughly four orders of magnitude larger than that required for neutral hydrogen (HI) modelling, and rerunning the \emph{N}-body simulations at the required resolution is computationally prohibitive. We therefore run the approximate structure formation code \textsc{PINOCCHIO} from matched initial conditions at higher resolution to augment a \textsc{CosmoGridV1} simulation with low-mass halos. At matched resolution, the \textsc{PINOCCHIO} halo mass functions agree with \textsc{CosmoGridV1} to within 10\% over most of the mass range, and the halo-mass-weighted power spectra typically agree to within 5\% for $k \lesssim 0.3\,h\,\mathrm{Mpc}^{-1}$ at $z=0$, $1$, and $2$. Increasing the resolution from $832^3$ to $5888^3$ particles lowers the minimum halo mass from $\sim\qty{e13}{\hMsun}$ to $\sim\qty{e9}{\hMsun}$, sufficient for HI modelling. We find that the added low-mass halos trace the fine structure of the original cosmic web, while the large-scale clustering of massive halos is preserved. The resulting \qty{21}{\cm} maps trace the same structures as the \textsc{CosmoGridV1} matter field, enabling future simulation-based cross-correlation studies with its existing probes. We make the augmentation pipeline, the augmented halo catalogues including the halo merger histories, and the resulting \qty{21}{\cm} maps publicly available.
}

\begin{document}
\maketitle
\flushbottom

\section{Introduction}
\label{sec:Introduction}

Post-reionisation \qty{21}{\cm} intensity mapping offers an efficient way to map the large-scale structure of the Universe over a wide range of redshifts \cite{Battye_2004, Wyithe_Loeb_2007, Chang_2008, Loeb_Wyithe_2008, Peterson_2009, Seo_2010, Bagla_2010, Ansari_2012, Bull_2015}. The hyperfine transition between the two spin states of the ground state of neutral hydrogen (HI) produces a spectral line at a rest wavelength of \qty{21}{\cm}. As the Universe expands, the wavelength of this radiation is stretched, allowing the observed wavelength to be directly related to the redshift of the emitting HI source. Rather than resolving individual sources to determine their redshifts, intensity mapping therefore measures the integrated emission from unresolved HI sources, making it possible to map out large cosmological volumes in relatively short observation times.

Cross-correlating the \qty{21}{\cm} signal with other cosmological probes can help mitigate systematic effects in \qty{21}{\cm} intensity mapping measurements, such as foreground contamination, signal loss from foreground cleaning, and instrumental effects \cite{Pourtsidou_2017, Cunnington_2019, Moodley_2025, Naidoo_2026}, thereby facilitating the detection of the cosmological HI signal \cite{HIPASS_cross_6dFGRS_2009, GBT_cross_DEEP2_2010, GBT_cross_WiggleZ_2013, Parkes_cross_2dFGRS_2018, Parkes_stacking_2dFGRS_2020, Parkes_cross_WiggleZ_2021, GBT_cross_eBOSS_WiggleZ_2022, CHIME_stacking_eBOSS_2023, MeerKAT_cross_WiggleZ_2023, CHIME_cross_eBOSSLyalpha_2024, MeerKAT_stacking_GAMA_2025, MeerKAT_cross_WiggleZ_2025, MeerKAT_cross_GAMA_2025}. Furthermore, combining \qty{21}{\cm} intensity mapping with other cosmological probes can improve cosmological parameter constraints \cite{Padmanabhan_2020, Berti_2024, Moodley_2025, Naidoo_2026}. In particular, the excellent redshift resolution of \qty{21}{\cm} intensity mapping can be exploited to calibrate the redshift distributions of photometric galaxy samples \cite{Alonso_2017, Cunnington_redshift_estimation_2019}. To interpret the results of such cross-correlation studies, simulations provide a powerful tool for modelling the physics and complex systematic effects associated with each probe. For this purpose, the simulations need to describe HI and other tracers within a common realisation of the cosmic density field.

In an earlier paper \cite{Hitz_2025}, we developed a fast simulation method for the post-reionisation \qty{21}{\cm} signal based on the halo model. The large cosmological volumes required for intensity mapping, together with the high halo mass resolution of $\sim\qty{e9}{\hMsun}$ needed to capture the bulk of the HI abundance, make the use of conventional \emph{N}-body simulations followed by a halo finder computationally prohibitive. We therefore used the approximate but computationally efficient structure formation code \textsc{PINOCCHIO} \cite{Monaco_2002, Monaco_2013, Munari_2017, Rizzo_2017} to generate dark matter halo catalogues on the past light cone, which were then populated with HI according to an HI--halo mass relation. In a follow-up paper \cite{Hitz_2026}, these simulations were incorporated into a forward modelling pipeline for the Hydrogen Intensity and Real-time Analysis eXperiment (HIRAX) \cite{HIRAX_2016, HIRAX_2022}, a drift-scan radio interferometer currently under construction, specifically designed to perform \qty{21}{\cm} intensity mapping over the redshift range $0.78 < z < 2.55$. The pipeline accounts for the instrumental response, foreground emission, thermal noise, and foreground filtering. Since the positions of the emitting sources are known by construction in our simulations, we were able to forecast the statistical significance of a signal detection through source stacking, a cross-correlation technique in which the observed signal is averaged at the known positions of the emitting sources.

This simulation framework could be extended to include other cosmological probes by constructing each additional observable from the same \textsc{PINOCCHIO} realisation. An alternative is to apply our HI simulation framework to an existing \emph{N}-body simulation suite that already provides other probes. \textsc{CosmoGridV1} \cite{Kacprzak_2023}, a large suite of \emph{N}-body light cone simulations designed for map-level, simulation-based cosmological inference, is particularly well suited for this purpose. It was generated using the \textsc{PKDGRAV3} code \cite{PKDGRAV3_2017} and provides full-sky particle count shells from which projected maps of galaxy clustering and weak gravitational lensing were derived for Stage-III analyses, together with intrinsic alignment maps that model the contamination of the weak lensing signal by the intrinsic alignment of galaxies. Since the \textsc{CosmoGridV1} simulations achieve a halo mass resolution of only $\sim\qty{e13}{\hMsun}$, they do not resolve the low-mass halo population relevant for \qty{21}{\cm} intensity mapping. As indicated above, repeating the entire \emph{N}-body simulation suite at the required resolution for HI would be computationally prohibitive.

Several approaches have been developed to extend the effective halo mass resolution of cosmological simulations. For example, \cite{de_la_Torre_2013} reconstructed unresolved halos by stochastically sampling a density field inferred from resolved halos using a conditional halo mass function, while \cite{Angulo_2014} populated the simulated matter density field with sub-resolution halos according to their expected abundance and bias. In the context of \qty{21}{\cm} intensity mapping, \cite{Seehars_2016} adopted a similar approach, generating low-mass halos from a conditional halo mass function and assigning HI to them according to an HI--halo mass relation. More recently, machine learning techniques have been employed to reconstruct small-scale structures and halo populations from low-resolution simulations \cite{Li_2021, Ni_2021, Schaurecker_2022, Pandey_2025}, as well as to generate \qty{21}{\cm} intensity maps from dark-matter-only simulations \cite{Mishra_2026}.

Building on our previous HI simulation framework, we aim to reproduce a \textsc{CosmoGridV1} realisation with \textsc{PINOCCHIO} at the increased mass resolution required for HI, using the resulting halo catalogue in place of the existing one. For this purpose, matching only the cosmological parameters and two-point statistics between the simulations is insufficient, since two independent realisations of the cosmic density field can have statistically identical power spectra while containing structures at different positions. Cross-correlating observables derived from such independent realisations would thus yield a vanishing signal. Instead, we need to match the initial conditions of \textsc{PINOCCHIO} to those used by \textsc{PKDGRAV3} in the generation of \textsc{CosmoGridV1}. This enables us to generate \qty{21}{\cm} intensity maps tracing the same underlying density field as the existing \textsc{CosmoGridV1} observables, facilitating cross-correlation studies.

In this work, we restrict the halo augmentation to a single \textsc{CosmoGridV1} simulation as a proof of concept to assess the accuracy and limitations of this approach. This lays the groundwork for extending the method to multiple simulations and potentially the full simulation suite in future work. We test this approach by comparing halo catalogues at the snapshot level, first at the original \textsc{CosmoGridV1} resolution and then at the higher resolution used for halo augmentation. We examine halo positions, mass functions, and power spectra at several redshifts to characterise the agreement between the structures in the matched simulations and assess the effects of increasing the \textsc{PINOCCHIO} resolution. We then use the higher-resolution \textsc{PINOCCHIO} simulation to generate \qty{21}{\cm} maps and compare them with the cosmological maps available in \textsc{CosmoGridV1}.

Although \qty{21}{\cm} intensity mapping is our primary motivation, the need to resolve low-mass halos extends to other applications. Galaxy population models that connect galaxy properties to dark matter halos also require catalogues with sufficient mass resolution to resolve the host halos and subhalos of the galaxies being modelled. For example, the clustering extension of \textsc{GalSBI} \cite{Fischbacher_2025} links galaxy populations to simulated halo and subhalo catalogues through abundance matching \cite{Fischbacher_2026}. Extending the halo mass range of existing simulations towards lower masses could therefore benefit galaxy modelling as well as \qty{21}{\cm} simulations.

\medskip

The rest of this paper is organised as follows. Section~\ref{sec:Simulations} introduces \textsc{CosmoGridV1} and our \textsc{PINOCCHIO}-based \qty{21}{\cm} simulations. Section~\ref{sec:Halo Augmentation Pipeline} describes our halo augmentation method, which consists of matching the initial conditions between \textsc{PKDGRAV3} and \textsc{PINOCCHIO} and increasing the resolution of the latter. In section~\ref{sec:Results}, we compare the halo catalogues and demonstrate the construction of HI maps associated with the \textsc{CosmoGridV1} density field. Finally, we conclude in section~\ref{sec:Conclusion}.

\section{Simulations}
\label{sec:Simulations}

Before turning to the initial condition matching and halo augmentation, we describe the two simulation frameworks that we aim to connect: the \textsc{CosmoGridV1} \emph{N}-body simulations and the \textsc{PINOCCHIO}-based \qty{21}{\cm} simulations.

\subsection{CosmoGridV1}
\label{sec:CosmoGrid}

\paragraph{Simulation suite.} \textsc{CosmoGridV1} \cite{Kacprzak_2023} is a suite of \emph{N}-body simulations designed for map-level cosmological inference with Stage-III photometric surveys. The suite samples 2500 cosmologies in the six-dimensional $w$CDM parameter space spanned by $\Omega_\text{m}$, $\sigma_8$, $w_0$, $H_0$, $n_\text{s}$, and $\Omega_\text{b}$, with seven independent realisations per grid point, assuming a flat cosmology and three degenerate neutrino species with a total mass of $\sum m_\nu = \qty{0.06}{\eV}$. In addition, it comprises 200 independent realisations at the fiducial cosmology\footnote{The fiducial cosmology is given by $\Omega_\text{m} = 0.26$, $\sigma_8 = 0.84$, $w_0 = -1$, $H_0 = 67.36\,\mathrm{km\,s^{-1}\,Mpc^{-1}}$, $n_\text{s} = 0.9649$, and $\Omega_\text{b} = 0.0493$.}, each accompanied by twelve simulations in which one of the six parameters is shifted by $\pm \Delta$ for derivative estimation, as well as 28 benchmark simulations, amounting to a total of 20\,128 simulations. The simulations were generated with the \emph{N}-body code \textsc{PKDGRAV3} \cite{PKDGRAV3_2017}, which computes gravitational forces with a fast multipole method and evolves particles with individual adaptive time steps. In the standard \textsc{CosmoGridV1} runs, \textsc{PKDGRAV3} evolved $832^3$ particles in a periodic comoving box of side length \qty{900}{\hMpc}. As a proof of concept, we perform the initial condition matching and halo augmentation on a single realisation at the fiducial cosmology (\texttt{run\_0000}).

\paragraph{Data products.} For each simulation, \textsc{CosmoGridV1} provides the raw dark matter particle light cone up to $z = 3.5$, halo catalogues from snapshots of the simulation box at each time step, and projected full-sky Stage-III maps of galaxy clustering, weak lensing, and intrinsic alignment. The light cone is stored as particle count maps in 69 concentric redshift shells at a \texttt{HEALPix} \cite{HEALPix_2005} resolution of $\textit{NSIDE}=2048$, as well as at a lower resolution of $\textit{NSIDE}=512$, both with and without baryonification. The halo catalogues contain friends-of-friends halos with a linking length of 0.2 times the mean particle separation and a minimum of 150 particles, resolving halos down to masses of order \qty{e13}{\hMsun}. The Stage-III maps were obtained by projecting the $\textit{NSIDE}=512$ particle count shells along the line of sight using probe-specific redshift kernels for four tomographic bins, where the galaxy clustering maps assume a linear galaxy bias of unity. Since the light cone extends beyond a single simulation box, box replications are required to fill the light cone volume. To avoid repeatedly sampling the same structures along a line of sight, \textsc{CosmoGridV1} employs a shell permutation scheme: the light cone is divided into groups of redshift shells, each spanning approximately one box length in the radial direction, and each group is taken from an independent simulation with different initial conditions. The seven independent realisations available per cosmology allow light cones up to $z = 3.5$ to be constructed without using the same simulation for more than one shell group. In addition, each shell group is randomly flipped (up--down and left--right) and rotated before projection into the maps.

\paragraph{Additional probes.} Beyond the released maps, further data products can be derived from the \textsc{PKDGRAV3} outputs and the \textsc{CosmoGridV1} particle count shells. In particular, the \textsc{UFalcon} code \cite{Sgier_2019, Sgier_2021, Reeves_2024} can be used to construct full-sky maps from light cone shells, including weak lensing convergence (and the corresponding shear), galaxy clustering assuming a linear bias, and intrinsic alignments for arbitrary redshift distributions, including e.g.\ those of Stage-IV surveys. The code also enables the construction of CMB lensing convergence maps and maps of the integrated Sachs--Wolfe effect. Combined with the \qty{21}{\cm} maps presented in this work, such products would broaden the range of possible cross-correlation analyses, for instance between \qty{21}{\cm} intensity mapping and CMB observations.

\subsection{Halo-Based 21 cm Simulations}
\label{sec:HI simulations}

\paragraph{PINOCCHIO.} To simulate the \qty{21}{\cm} signal, we follow the halo-model-based method developed in \cite{Hitz_2025}. It uses \textsc{PINOCCHIO} \cite{Monaco_2002, Monaco_2013, Munari_2017, Rizzo_2017}, a fast structure formation code that combines Lagrangian perturbation theory (LPT) with the extended Press--Schechter (excursion-set) formalism for ellipsoidal collapse \cite{Bond_1991, Monaco_1995, Monaco_1997} to generate the past light cone of dark matter halos. The code consists of two main parts: the computation of collapse times and LPT displacements for each particle, and the grouping of collapsed particles into halos.

It starts from a Gaussian realisation of the linear density contrast field for cold dark matter and baryons on a cubic grid at redshift 0, $\delta_\mathrm{cb}(\mathbf{x}, z{=}0)$, whose grid points are treated as particles with equal mass. In the first part, the density field is smoothed on a range of radii, and for each smoothing radius the redshift at which the particle would undergo ellipsoidal collapse is computed. The earliest of these collapse redshifts over all smoothing scales is assigned to the particle as its collapse time. Subsequently, the code computes the LPT displacement fields up to third order, which are used to determine the particle trajectories. In the second part, the collapsed particles are grouped into halos by the so-called fragmentation algorithm, which mimics hierarchical structure formation. The particles are processed in order of decreasing collapse redshift, starting with the earliest collapse. For each collapsed particle, its six nearest neighbours on the Lagrangian grid are inspected to decide whether the particle forms a new halo, is accreted onto an existing one, or is assigned to the filament structure. This sequential treatment makes it possible not only to construct the halo past light cone on-the-fly but also to store the halo merger histories with very fine time sampling. The latter is particularly important for the galaxy modelling mentioned in section~\ref{sec:Introduction}, in which subhalos are assigned to their host halos according to the halo merger histories. The free parameters of the fragmentation algorithm are calibrated to reproduce the halo mass function of friends-of-friends halos identified with a linking length of 0.2 times the mean particle separation \cite{Monaco_2002, Monaco_2013, Munari_2017}, consistent with the halo definition used in \textsc{CosmoGridV1}.

This approach differs fundamentally from that of an \emph{N}-body code such as \textsc{PKDGRAV3}, which integrates the equations of motion of individual particles by computing the gravitational forces between them at every time step. An \emph{N}-body simulation thus follows the fully non-linear evolution of the matter distribution, including the internal structure of halos, and its primary output is the particle distribution, from which halos are identified only in post-processing with a halo finder, for example a friends-of-friends algorithm. \textsc{PINOCCHIO}, in contrast, predicts the collapse times and displacements of the particles analytically and directly delivers a halo catalogue with halo masses, positions, velocities, and merger histories. The matter distribution itself is described only by the LPT displacements, which are accurate on large scales but do not capture the non-linear structure within and around halos. In return, \textsc{PINOCCHIO} is significantly less computationally expensive than an \emph{N}-body simulation combined with a halo finder, while reproducing several halo statistics to within 5--10\% \cite{Monaco_2013, Munari_2017}. Our framework exploits these complementary strengths: probes that depend on the full matter distribution, such as weak lensing, are taken from the \textsc{CosmoGridV1} particle shells, whereas the \qty{21}{\cm} signal, which is modelled through the halo population, is obtained from the \textsc{PINOCCHIO} halo catalogues.

\paragraph{HI--halo mass relation.} 
\begin{figure}
    \centering
    \includegraphics[width=0.75\textwidth]{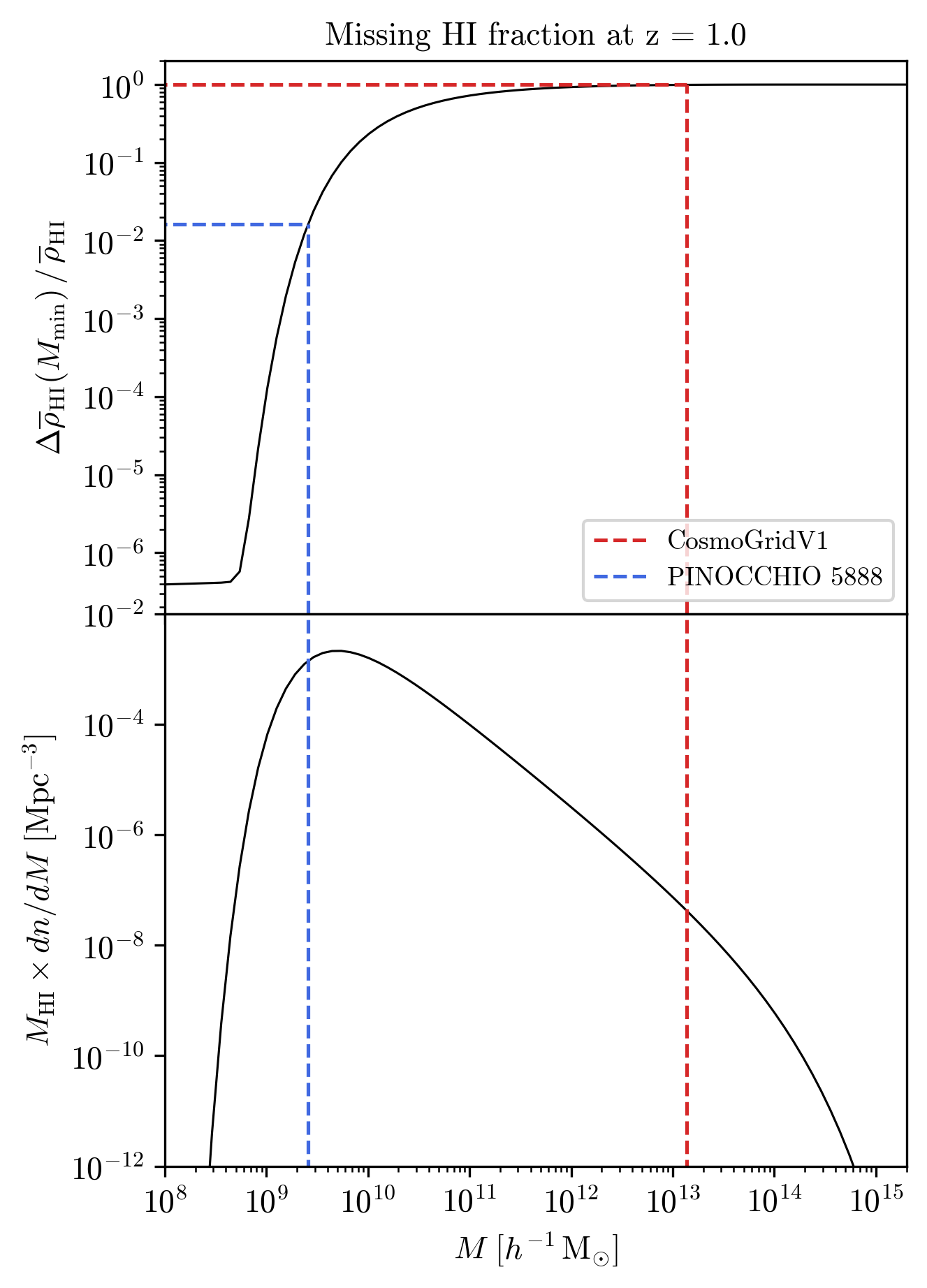}
    \caption{Lower panel: halo mass function weighted by the HI mass at $z=1$, i.e.\ the integrand of equation~\eqref{eq:mean HI density}. Upper panel: fraction of the total HI density that is missed when halos below a given minimum mass are neglected. The red and blue dashed lines indicate the minimum halo masses of \textsc{CosmoGridV1} and of our \textsc{PINOCCHIO} simulation with increased resolution, respectively.}
    \label{fig:HI_loss}
\end{figure}
After producing the halo past light cone with \textsc{PINOCCHIO}, we assign the HI mass, $M_\text{HI}$, to each halo according to the empirical HI--halo mass relation of~\cite{Padmanabhan_2017}:
\begin{equation}
M_\text{HI}(M,z) = \alpha f_\text{H,c} M \biggl (\frac{M}{10^{11}\,\unit{\hMsun}} \biggr)^{\beta} \exp \biggl[- \Bigl( \frac{v_\text{c,0}}{v_\text{c}(M,z)} \Bigr)^3 \biggr],
\label{eq:MHI-M relation}
\end{equation}
where $M$ is the halo mass, $\alpha$ is the fraction of HI in halos relative to the cosmic hydrogen mass fraction $f_\text{H,c} = (1-Y_\text{p})\Omega_\text{b} / \Omega_\text{m}$, with $Y_\text{p}$ the primordial helium mass fraction, and $v_\text{c}(M,z)$ is the halo virial velocity as a function of halo mass and redshift \cite{Barnes_2014}. We adopt the best-fit values $\alpha=0.09$, $\beta=-0.58$, and $\log_{10}[ v_\text{c,0}/(\mathrm{km \, s}^{-1})] = 1.56$ from \cite{Padmanabhan_2017}.

The exponential suppression at low virial velocities sets a redshift-dependent mass scale below which halos retain little HI due to reduced self-shielding against ionising radiation. Nevertheless, due to their large abundance, low-mass halos contribute significantly to the total cosmic HI content. The lower panel of figure~\ref{fig:HI_loss} shows the halo mass function\footnote{We adopt the mass function of Watson et al. \cite{Watson_2013}.} weighted by the HI mass at $z=1$, i.e.\ the integrand of the mean HI density:
\begin{equation}
    \overline{\rho}_\text{HI}(z) = \int M_\text{HI}(M,z) \, \frac{dn(M,z)}{dM} \, dM.
    \label{eq:mean HI density}
\end{equation}
The upper panel shows the missing HI fraction, i.e.\ the fraction of the total HI density that is lost when halos below a given minimum mass are neglected. A significant part of the HI content resides in halos below \qty{e10}{\hMsun}, so the mass resolution of the simulation needs to extend below this scale. The red dashed line indicates the minimum halo mass of the \textsc{CosmoGridV1} simulation at the fiducial cosmology. With $832^3$ particles in a \qty{900}{\hMpc} box and a minimum of 150 particles per halo, it amounts to \qty{1.36e+13}{\hMsun}, such that the \textsc{CosmoGridV1} halo catalogues miss most of the HI content.

\paragraph{Light cone and map construction.} Instead of simulating the full sky, we restrict the \textsc{PINOCCHIO} light cone to a volume overlapping the planned HIRAX survey, which allows us to allocate the available computational resources to reaching the halo mass resolution required for HI. Specifically, we simulate the past light cone for declinations between \qty{-45}{\degree} and \qty{-15}{\degree} over the redshift range $0.77 < z < 1.03$, covering the frequency range from \qtyrange{700}{800}{\MHz}.\footnote{The light cone is extended slightly beyond the \qty{800}{\MHz} edge, down to $z=0.77$, to ensure that the highest-frequency channel is fully covered.} Using the same fiducial cosmology and box size as the \textsc{CosmoGridV1} run, we increase the resolution to $5888^3$ particles for the halo augmentation. With a minimum of 10 particles per halo, this yields a halo mass resolution of \qty{2.56e+9}{\hMsun}, indicated by the blue dashed line in figure~\ref{fig:HI_loss}, at which only about 1.6\% of the total cosmic HI content at $z=1$ is missed.

To construct the final \qty{21}{\cm} maps, we follow \cite{Hitz_2025} and bin the light cone into 64 equally spaced frequency channels of width \qty{1.5625}{\MHz}, corresponding to $\Delta z \approx 0.004$, on a \texttt{HEALPix} grid with $\textit{NSIDE}=512$. We then convert the total HI mass in each voxel into the corresponding \qty{21}{\cm} brightness temperature, $T_\mathrm{b}$, following \cite{Bull_2015}.

\section{Halo Augmentation Pipeline}
\label{sec:Halo Augmentation Pipeline}

A central part of this paper is the development of a pipeline that runs \textsc{PINOCCHIO} with initial conditions matched to a given \textsc{CosmoGridV1} simulation.\footnote{The complete augmentation pipeline is publicly available at \url{https://cosmo-gitlab.phys.ethz.ch/cosmo_public/CosmoGrid-augmentation}.} Its core consists of generating the linear density contrast, $\delta_\mathrm{cb}(\mathbf{x}, z{=}0)$, on a grid from the same white-noise realisation that was used for the initial conditions of the \textsc{CosmoGridV1} run. In our context, halo augmentation refers to running \textsc{PINOCCHIO} from these matched initial conditions at a higher resolution than that of the original simulation and using the full \textsc{PINOCCHIO} halo catalogue, including the massive halos already resolved by \textsc{CosmoGridV1}, in place of the \textsc{CosmoGridV1} halos. In this section, we describe the individual steps of the pipeline.

\paragraph{Linear-theory input.}  In the production of \textsc{CosmoGridV1}, \textsc{PKDGRAV3} took all of its linear-theory input from a \textsc{CLASS} \cite{CLASS_2011} file that was generated and transformed into \emph{N}-body gauge with \textsc{CO$N$CEPT} \cite{CONCEPT_2019}. This file contains the background evolution of the simulated Universe as well as the transfer functions of the individual species, i.e.\ cold dark matter and baryons, photons, massive neutrinos, and a dark-energy fluid, together with the \emph{N}-body-gauge metric perturbations. The simulation particles trace the combined cold dark matter and baryon component, while the other species are evolved linearly on a grid. As a first step in our pipeline, we reproduce this \textsc{CLASS} file using the same code versions and settings as in the production of the \textsc{CosmoGridV1} simulation. These include high-precision settings for the photon and neutrino hierarchies and three degenerate massive neutrino species with $m_\nu = \sum m_\nu/3 = \qty{0.02}{\eV}$, whose temperature is set such that $N_\mathrm{eff} = 3.046$. The file serves two purposes: \textsc{PKDGRAV3} requires it to reproduce the \textsc{CosmoGridV1} initial conditions, and we also use it to compute the tabulated functions that \textsc{PINOCCHIO} needs to model the scale-dependent growth induced by massive neutrinos.

\paragraph{Generating initial conditions.} To generate the initial conditions, we run \textsc{PKDGRAV3} with the parameters of the original simulation by providing it with the \textsc{CLASS} file, the primordial amplitude $A_\text{s}$, the spectral index $n_\text{s}$, the random seed, and the settings for fixed amplitudes and phases. Instead of running \textsc{PKDGRAV3} in simulation mode, which would generate and evolve the particles, we run it in analysis mode and use its routine for adding the linear signal to the grid.\footnote{We use the function \href{https://pkdgrav3.readthedocs.io/en/latest/extensions.html\#PKDGRAV.add_linear_signal}{\texttt{add\_linear\_signal}} of \textsc{PKDGRAV3}.} We set the grid size to $832^3$ to run \textsc{PINOCCHIO} at the \textsc{CosmoGridV1} resolution, or to $5888^3$ for the halo augmentation. On this grid, \textsc{PKDGRAV3} writes the linear density contrast of cold dark matter and baryons in Fourier space at $z=0$,
\begin{equation}
  \delta_\mathrm{cb}(\mathbf{k}, z{=}0) =
  \left[\frac{2\pi^2}{k^3}\,A_\mathrm{s}
  \left(\frac{k}{k_\mathrm{p}}\right)^{n_\mathrm{s}-1}\right]^{1/2}
  T_\mathrm{cb}(k, z{=}0)\; W(\mathbf{k})\; L_\mathrm{box}^{-3/2},
  \label{eq:delta_cb}
\end{equation}
where $k_\mathrm{p} = 0.05\,\mathrm{Mpc}^{-1}$ is the pivot scale of the primordial power spectrum, $T_\mathrm{cb}$ is the \emph{N}-body-gauge transfer function of cold dark matter and baryons, $W(\mathbf{k})$ is complex white noise, and $L_\mathrm{box}$ is the box side length. The normalisation factor $L_\mathrm{box}^{-3/2}$ ensures that the inverse Fourier transform yields the real-space linear density contrast $\delta_\mathrm{cb}(\mathbf{x}, z{=}0)$. Since the white noise is drawn with the same random number generator and seed as in the original \textsc{CosmoGridV1} initial conditions, every Fourier mode resolved by the $832^3$ grid has the same amplitude and phase as in \textsc{CosmoGridV1}. Increasing the grid size to $5888^3$ adds modes on smaller scales, which introduce additional small-scale power drawn from the same cosmology.

\paragraph{Running PINOCCHIO.} Massive neutrinos make the growth of structure scale dependent. \textsc{PINOCCHIO} accounts for this when provided with tables of the cold dark matter and baryon power spectrum, $P_\text{cb}(k,z)$, and of the dimensionless expansion rate, $E(z) = H(z)/H_0$ \cite{Rizzo_2017}. We compute both from the \textsc{CLASS} file. The expansion rate is taken from the \textsc{CLASS} background and therefore includes the contributions of radiation, massive neutrinos, and the dark-energy fluid. The power spectrum is computed as the product of the primordial power spectrum and the squared transfer function of cold dark matter and baryons,
\begin{equation}
  P_\mathrm{cb}(k, z) =
  \frac{2\pi^2}{k^3}\,A_\mathrm{s}
  \left(\frac{k}{k_\mathrm{p}}\right)^{n_\mathrm{s}-1}
  T_\mathrm{cb}^2(k, z).
  \label{eq:power_spectrum}
\end{equation}
We run \textsc{PINOCCHIO}\footnote{We use a slightly modified version of \textsc{PINOCCHIO} v5.1, publicly available at \url{https://cosmo-gitlab.phys.ethz.ch/cosmo_public/Pinocchio/-/tree/augmentation}.} compiled with scale-dependent growth and third-order LPT displacements. As input, we provide the \textsc{CosmoGridV1} fiducial cosmological parameters, the linear density contrast $\delta_\mathrm{cb}(\mathbf{x}, z{=}0)$ as the initial condition, and the tabulated functions $P_\text{cb}(k,z)$ and $E(z)$. In practice, it is often computationally advantageous to provide the linear density contrast directly in Fourier space, $\delta_\mathrm{cb}(\mathbf{k}, z{=}0)$, as this is what \textsc{PINOCCHIO} uses internally.

\paragraph{Computational resources.} The simulations were performed on the Euler cluster at ETH Zurich. Running \textsc{PINOCCHIO} with $5888^3$ particles and a minimum of 10 particles per halo for the light cone defined in section~\ref{sec:HI simulations}, including the output of halo catalogue snapshots at $z=0$, $1$, and $2$ and of the halo merger histories, required 2944 CPU cores and about \qty{70}{\tera\byte} of total memory distributed over 250 nodes. Notably, each core held exactly two grid planes. The computation of $\delta_\mathrm{cb}(\mathbf{k}, z{=}0)$ with \textsc{PKDGRAV3} required about a third of the computational resources of the \textsc{PINOCCHIO} simulation. In total, augmenting a single \textsc{CosmoGridV1} simulation therefore requires about 12\,000 CPU hours.

\section{Results}
\label{sec:Results}

In this section, we compare the \textsc{CosmoGridV1} simulation \texttt{run\_0000} at the fiducial cosmology with the \textsc{PINOCCHIO} simulations run from matched initial conditions. We consider two \textsc{PINOCCHIO} runs: one at the \textsc{CosmoGridV1} resolution, with $832^3$ particles and a minimum of 150 particles per halo (\textsc{PINOCCHIO 832}), and one at the increased resolution used for the halo augmentation, with $5888^3$ particles and a minimum of 10 particles per halo (\textsc{PINOCCHIO 5888}). Since \textsc{CosmoGridV1} provides halo catalogues only for snapshots of the simulation box and not on the past light cone, we compare the halo distributions at the snapshot level in section~\ref{sec:Halo Catalogues}, both qualitatively, using slices of the box, and quantitatively, using halo-by-halo matching, the halo mass function, and the halo-mass-weighted power spectrum. In section~\ref{sec:Sky Maps}, we then present the \qty{21}{\cm} maps obtained from \textsc{PINOCCHIO 5888} and show them alongside the Stage-III galaxy clustering and weak lensing maps provided by \textsc{CosmoGridV1}, as well as the corresponding intrinsic alignment maps, which enter weak lensing analyses as a contamination of the cosmological signal.

\subsection{Halo Catalogues}
\label{sec:Halo Catalogues}

\paragraph{Snapshot slices.}
\begin{figure}
    \centering
    \includegraphics[width=0.7\textwidth]{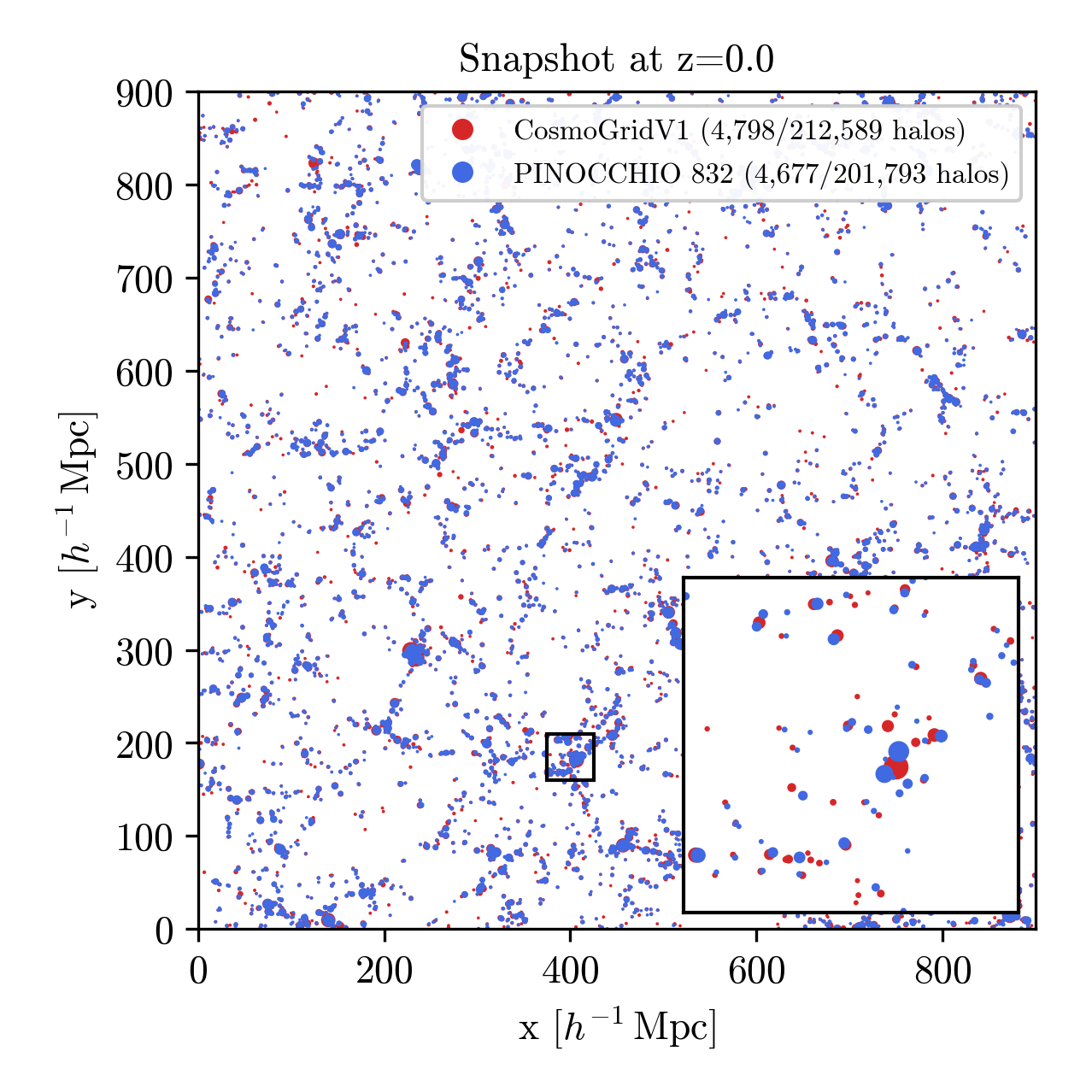}
    \caption{Halos of \textsc{CosmoGridV1} (red) and \textsc{PINOCCHIO 832} (blue) at $z=0$ in a \qty{20}{\hMpc} slice of the simulation box. \textsc{PINOCCHIO 832} is run from the same initial conditions and at the same resolution as \textsc{CosmoGridV1} ($832^3$ particles, minimum of 150 particles per halo). Marker sizes scale with the halo radius, $R \propto M^{1/3}$, with the same normalisation in all snapshot-slice figures. The inset shows a zoom into the $\qty{50}{\hMpc} \times \qty{50}{\hMpc}$ region marked by the black square. The legend gives the number of halos in the slice and in the full box.}
    \label{fig:halo distribution 832 at z=0}
\end{figure}
\begin{figure}
    \centering
    \includegraphics[width=0.7\textwidth]{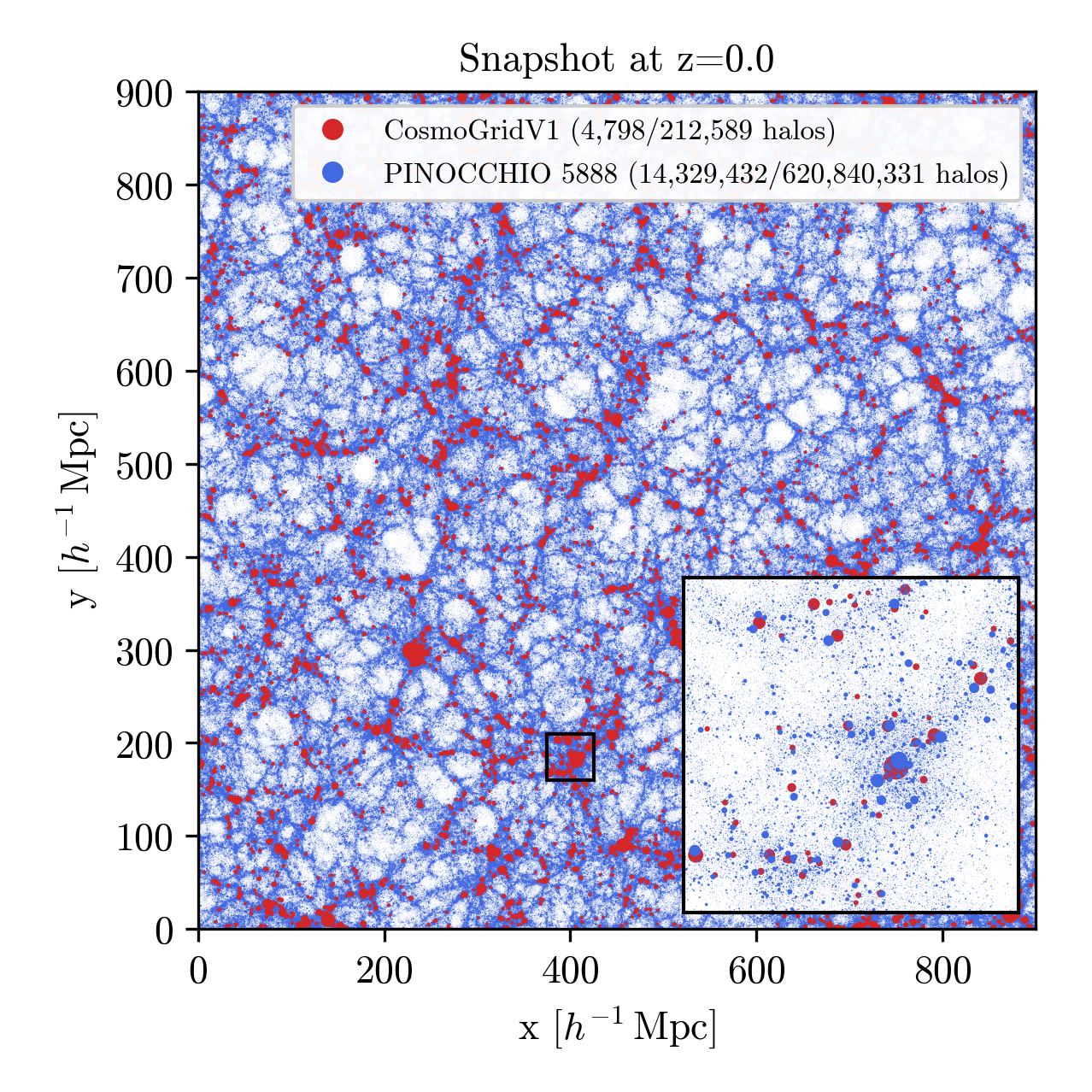}
    \caption{Same as figure~\ref{fig:halo distribution 832 at z=0}, but for the augmented halo field of \textsc{PINOCCHIO 5888} (blue), run from the same initial conditions at increased resolution ($5888^3$ particles, minimum of 10 particles per halo). The \textsc{CosmoGridV1} halos are shown in red.}
    \label{fig:halo distribution 5888 at z=0}
\end{figure}
Figures~\ref{fig:halo distribution 832 at z=0} and~\ref{fig:halo distribution 5888 at z=0} show the halo distributions in a \qty{20}{\hMpc}-thick slice through the \qty{900}{\hMpc} box at $z=0$. The corresponding slices at $z=1$ and $z=2$ are shown in appendix~\ref{app:Snapshot Slices}. The marker sizes scale with the halo radius, $R \propto M^{1/3}$, and use the same normalisation for all resolutions and redshifts, so that the growth of structure with decreasing redshift is visible both in the increasing number of halos and in the increasing masses of individual halos.

Figure~\ref{fig:halo distribution 832 at z=0} compares \textsc{CosmoGridV1} with \textsc{PINOCCHIO 832} and thus illustrates the initial condition matching directly. The halos of the two simulations trace the same large-scale structure, and many \textsc{CosmoGridV1} halos have a \textsc{PINOCCHIO} counterpart at nearly the same position, as can be seen in more detail in the inset. In total, \textsc{PINOCCHIO 832} identifies 5\% fewer halos than \textsc{CosmoGridV1} at $z=0$, and 2\% and 6\% more halos at $z=1$ and $z=2$, respectively. The inset also shows that some \textsc{CosmoGridV1} halos are split into two or more \textsc{PINOCCHIO} halos and vice versa. We attribute these differences to the approximate treatment of structure formation in \textsc{PINOCCHIO} and to the different halo identification algorithms, i.e.\ the friends-of-friends algorithm in \textsc{CosmoGridV1} and the fragmentation algorithm in \textsc{PINOCCHIO}.

Figure~\ref{fig:halo distribution 5888 at z=0} shows the augmented halo field of \textsc{PINOCCHIO 5888}. The total number of halos increases by a factor of about 3000, from $2 \times 10^5$ to $6 \times 10^8$. The additional low-mass halos trace the filaments of the cosmic web down to small scales and leave the voids clearly visible, while the massive halos remain at the positions of their \textsc{CosmoGridV1} counterparts. The augmented halo field is therefore consistent with the large-scale structure of the original simulation.

\paragraph{Halo matching.}
\begin{figure}
    \centering
    \includegraphics[width=0.64\textwidth]{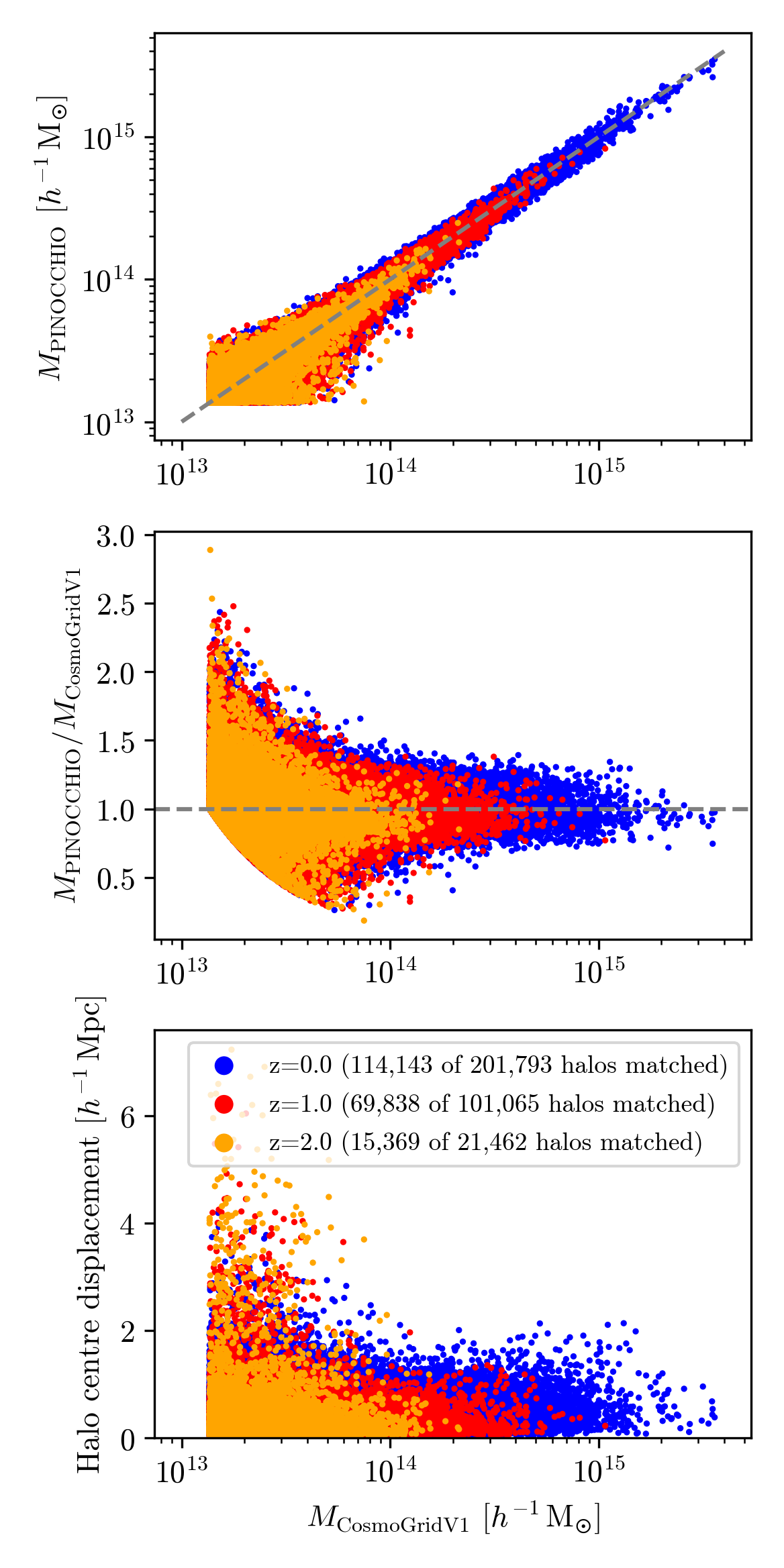}
    \caption{Halo-by-halo comparison of matched halos in \textsc{CosmoGridV1} and \textsc{PINOCCHIO 832} at $z=0$, $1$, and $2$. Upper panel: \textsc{PINOCCHIO} halo mass against \textsc{CosmoGridV1} halo mass. Middle panel: mass ratio. Lower panel: displacement between the halo centres. The legend gives the number of matched \textsc{PINOCCHIO} halos and the total number of \textsc{PINOCCHIO} halos.}
    \label{fig:matched halos}
\end{figure}
To quantify the correspondence on a halo-by-halo level, we match \textsc{PINOCCHIO 832} halos to \textsc{CosmoGridV1} halos by a nearest-neighbour search in a four-dimensional space spanned by the three coordinates of the halo centre and a length scale $R$. Following the convention of \cite{Monaco_2002}, we define $R=[M/(\Omega_\mathrm{cb}\rho_\mathrm{c})]^{1/3}$ as the side length of a cube containing the halo mass at the mean density of cold dark matter and baryons.\footnote{Here, $\Omega_\mathrm{cb}$ is the combined cold dark matter and baryon density parameter, and $\rho_\mathrm{c}$ is the critical density, both at $z=0$.} Including $R$ ensures that matched halos are close in both position and mass. For each \textsc{PINOCCHIO} halo, we identify the two nearest \textsc{CosmoGridV1} halos in this space and accept the nearest as a match only if it is at least five times closer than the second-nearest, so that only unambiguous matches are kept. As shown in figure~\ref{fig:matched halos}, we find counterparts for 57\%, 69\%, and 72\% of the \textsc{PINOCCHIO} halos at $z=0$, $1$, and $2$, respectively. The masses of matched halos agree well above $\sim\qty{e14}{\hMsun}$, with a scatter that increases towards the mass threshold, and the centres of matched halos are typically displaced by less than \qty{2}{\hMpc}.

\paragraph{Halo mass function.}
\begin{figure}
    \centering
    \includegraphics[width=0.75\textwidth]{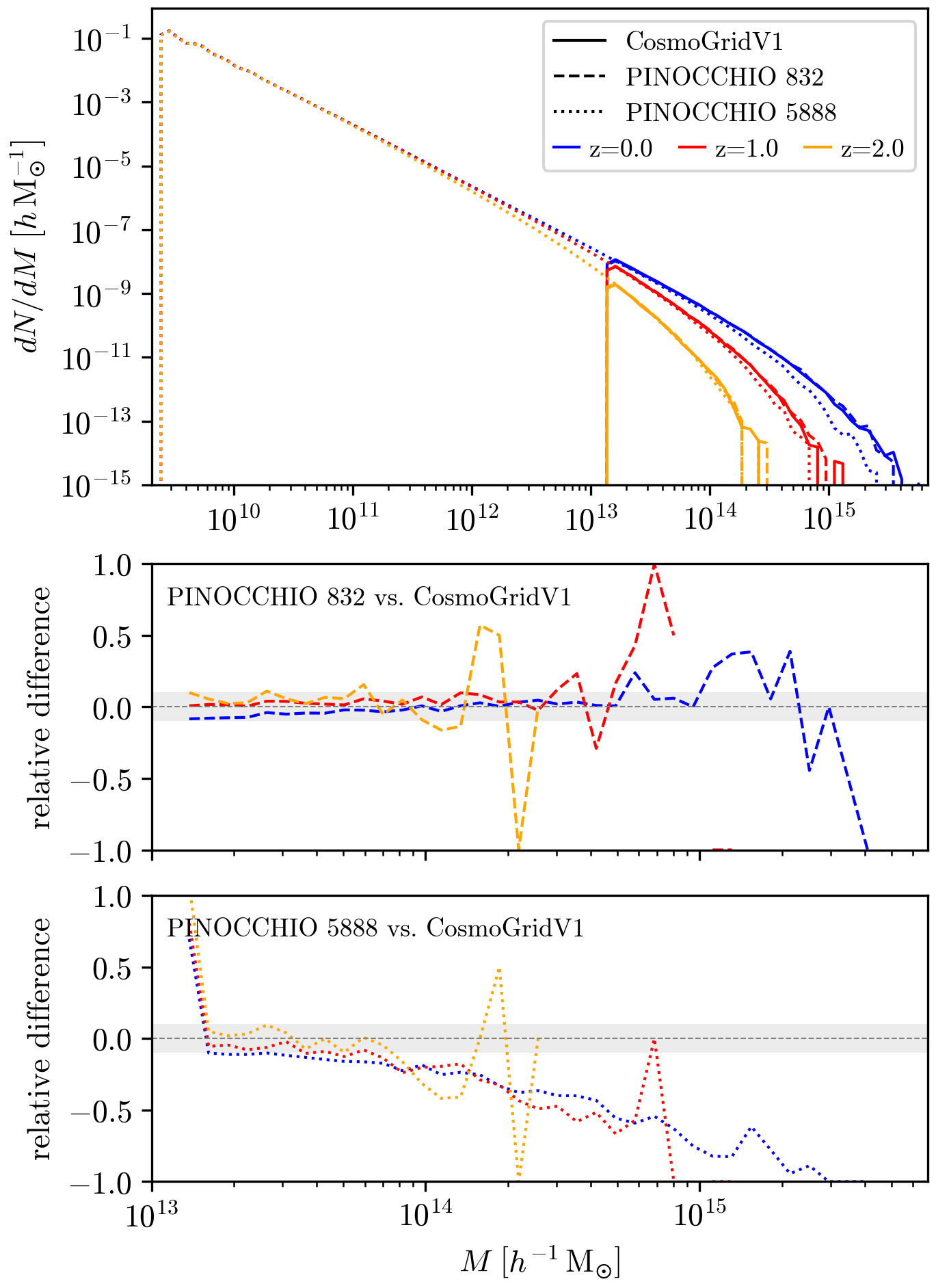}
    \caption{Upper panel: halo mass functions of \textsc{CosmoGridV1} (solid), \textsc{PINOCCHIO 832} (dashed), and \textsc{PINOCCHIO 5888} (dotted) at $z=0$, $1$, and $2$. Middle and lower panels: relative differences of \textsc{PINOCCHIO 832} and \textsc{PINOCCHIO 5888} with respect to \textsc{CosmoGridV1} above the \textsc{CosmoGridV1} mass threshold. The grey band indicates a relative difference of $\pm 10\%$.}
    \label{fig:mass comparison}
\end{figure}
The upper panel of figure~\ref{fig:mass comparison} shows the halo mass functions at $z=0$, $1$, and $2$. \textsc{PINOCCHIO 5888} extends the mass function by about four orders of magnitude below the \textsc{CosmoGridV1} threshold of \qty{1.36e+13}{\hMsun}, down to \qty{2.56e+9}{\hMsun}. The middle and lower panels show the relative differences with respect to \textsc{CosmoGridV1} for the two \textsc{PINOCCHIO} runs in the mass range covered by \textsc{CosmoGridV1}.

For \textsc{PINOCCHIO 832}, the mass functions agree with \textsc{CosmoGridV1} to within 10\% up to \qty{e14}{\hMsun} at $z=2$, \qty{3e14}{\hMsun} at $z=1$, and \qty{e15}{\hMsun} at $z=0$. At $z=0$, \textsc{PINOCCHIO} slightly underpredicts the abundance of halos close to the lower mass limit by 5--8\%, consistent with the lower total number of halos found above. This level of agreement is in line with earlier comparisons of \textsc{PINOCCHIO} with \emph{N}-body simulations \cite{Monaco_2013, Munari_2017, Rizzo_2017}. At the highest masses, the relative differences fluctuate strongly because only a few halos populate each mass bin in a single \qty{900}{\hMpc} box.

For \textsc{PINOCCHIO 5888}, the mass function deviates more strongly from \textsc{CosmoGridV1}. \textsc{PINOCCHIO 5888} contains 5--10\% fewer halos close to the lower mass limit, and the deficit grows with mass. A possible explanation is that, at higher resolution, the fragmentation algorithm splits some massive halos into several smaller ones, as is also visible in the inset in figure~\ref{fig:halo distribution 5888 at z=0}. This resolution dependence of the \textsc{PINOCCHIO} mass function is relevant for applications that rely on the massive end of the augmented catalogue. For the \qty{21}{\cm} signal, however, its impact on the mean HI density is negligible, since halos above \qty{1.36e+13}{\hMsun} contain only a small fraction of the total HI (see figure~\ref{fig:HI_loss}) and intensity mapping does not resolve the individual sources.

\paragraph{Halo power spectrum.}
\begin{figure}
    \centering
    \includegraphics[width=0.75\textwidth]{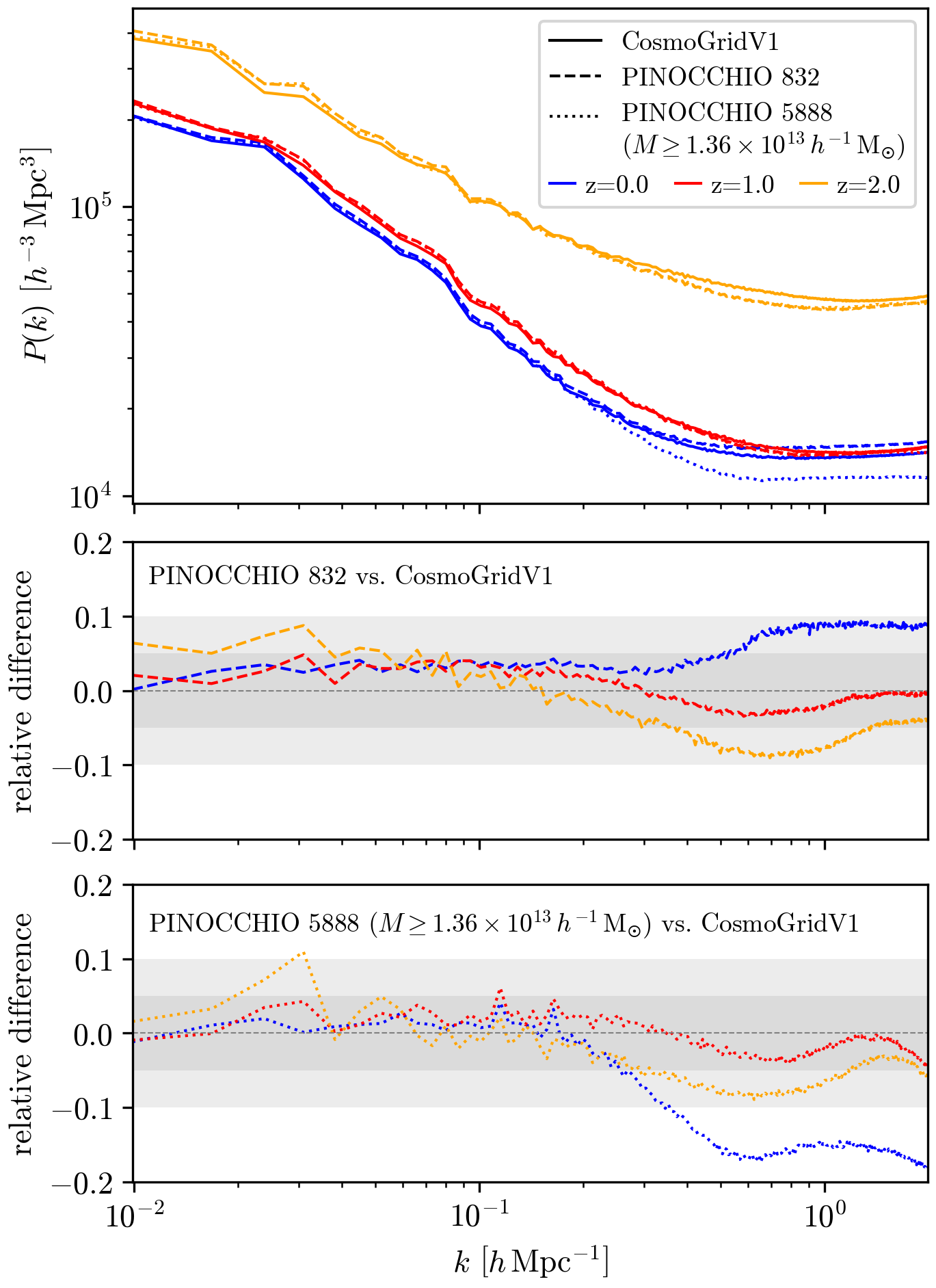}
    \caption{Upper panel: halo-mass-weighted power spectra of \textsc{CosmoGridV1} (solid), \textsc{PINOCCHIO 832} (dashed), and \textsc{PINOCCHIO 5888} (dotted) at $z=0$, $1$, and $2$. For \textsc{PINOCCHIO 5888}, only halos with $M \geq \qty{1.36e+13}{\hMsun}$, the \textsc{CosmoGridV1} mass limit, are included. Middle and lower panels: relative differences with respect to \textsc{CosmoGridV1}. The dark and light grey bands indicate relative differences of $\pm 5\%$ and $\pm 10\%$, respectively.}
    \label{fig:spectrum comparison}
\end{figure}
Figure~\ref{fig:spectrum comparison} shows the halo-mass-weighted power spectra together with their relative differences with respect to \textsc{CosmoGridV1}. For \textsc{PINOCCHIO 5888}, we only include halos above the \textsc{CosmoGridV1} mass limit of \qty{1.36e+13}{\hMsun} to compare the same halo population. Including all halos down to \qty{2.56e+9}{\hMsun} would lower the amplitude of the power spectrum, because low-mass halos have a halo bias below unity (see, e.g.\ \cite{Hitz_2025} for the halo-model expression of the mass-weighted power spectrum).

On large scales, $k \lesssim 0.3\,h\,\mathrm{Mpc}^{-1}$, both \textsc{PINOCCHIO} runs agree with \textsc{CosmoGridV1} to within 5\% at all three redshifts, except for a few noisy bins at $k < 0.04\,h\,\mathrm{Mpc}^{-1}$ at $z=2$. This is consistent with the 5--10\% agreement typically reported in comparisons of \textsc{PINOCCHIO} with \emph{N}-body simulations \cite{Monaco_2013, Munari_2017, Rizzo_2017}. On smaller scales, the power spectra approach a constant shot-noise level arising from the self-correlation of individual halos. Treating halos as point sources, the mass-weighted shot noise follows from the one-halo term of the halo-model power spectrum \cite{Hitz_2025}:
\begin{equation}
    P_\mathrm{SN} =
    \frac{\int dM \, \frac{dn}{dM}(M) \, M^2}{\left[\int dM \, \frac{dn}{dM}(M) \, M \right]^2},
    \label{eq:shot noise}
\end{equation}
where $dn/dM$ denotes the halo mass function. Due to the $M^2$ weighting in the numerator, the shot noise is sensitive to the rare, massive halos, so the small-scale deviations reflect differences in the high-mass end of the mass function. For \textsc{PINOCCHIO 832}, they remain within 10\% at all redshifts, whereas for \textsc{PINOCCHIO 5888} at $z=0$, the deficit of massive halos lowers the shot-noise level by about 15\%. For the same reason, the slightly better agreement of \textsc{PINOCCHIO 5888} at intermediate scales should not be over-interpreted, as the lower contribution from the missing massive halos may partly offset differences in the clustering amplitude. At $z=1$ and $2$, \textsc{PINOCCHIO 5888} agrees with \textsc{CosmoGridV1} as well as \textsc{PINOCCHIO 832} does.

\medskip

Overall, the comparison at matched resolution shows that the initial condition matching works: \textsc{PINOCCHIO 832} reproduces the positions, masses, abundance, and clustering of the \textsc{CosmoGridV1} halos at the level expected from \textsc{PINOCCHIO}'s approximate treatment of structure formation. At increased resolution, the added low-mass halos follow the large-scale structure of \textsc{CosmoGridV1}, as required for the halo augmentation, and the clustering of massive halos is preserved on large scales. However, the increased resolution results in a deficit of massive halos, which affects the small-scale, shot-noise-dominated part of the mass-weighted power spectrum but has a negligible effect on the HI content.

\subsection{Sky Maps}
\label{sec:Sky Maps}

\begin{figure}
    \centering

    \includegraphics[width=0.49\textwidth]{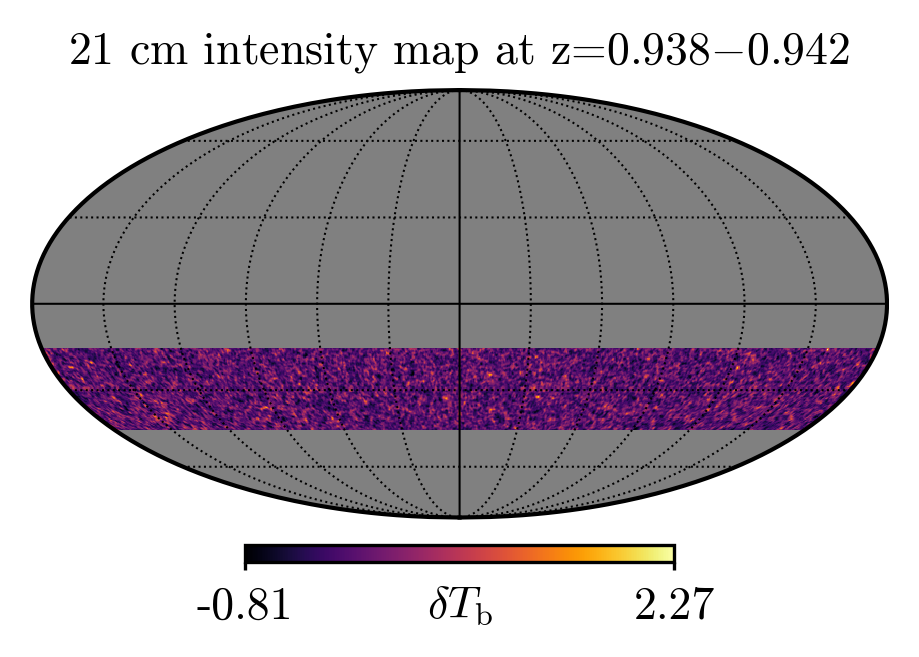}
    \hfill
    \includegraphics[width=0.49\textwidth]{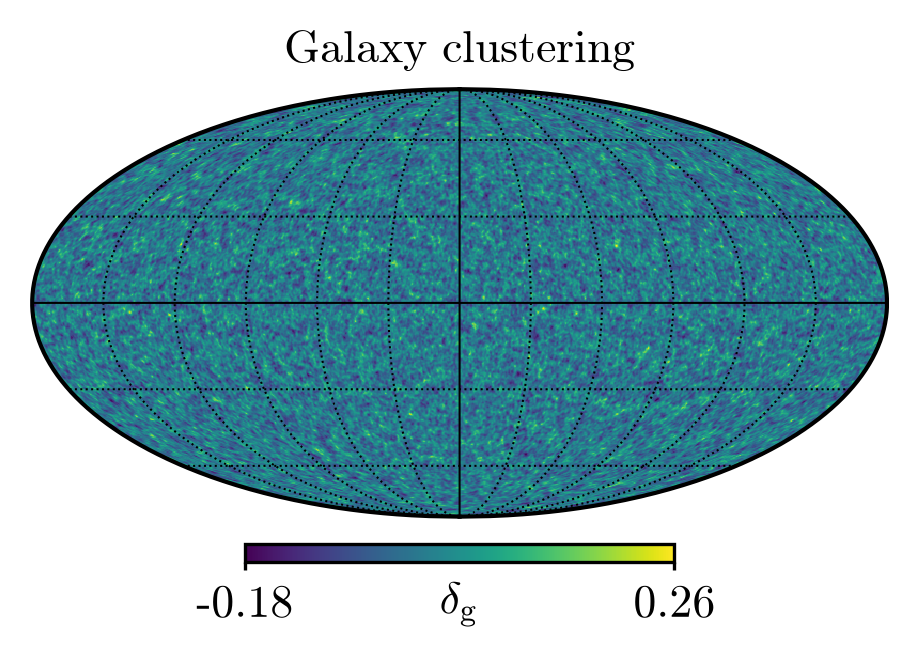}

    \vspace{0.5em}

    \includegraphics[width=0.49\textwidth]{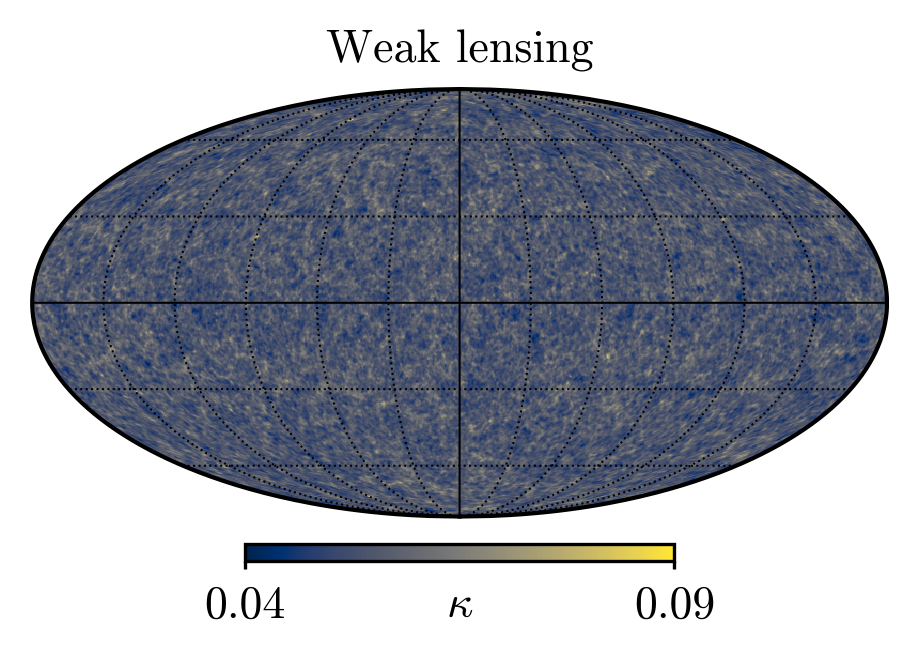}
    \hfill
    \includegraphics[width=0.49\textwidth]{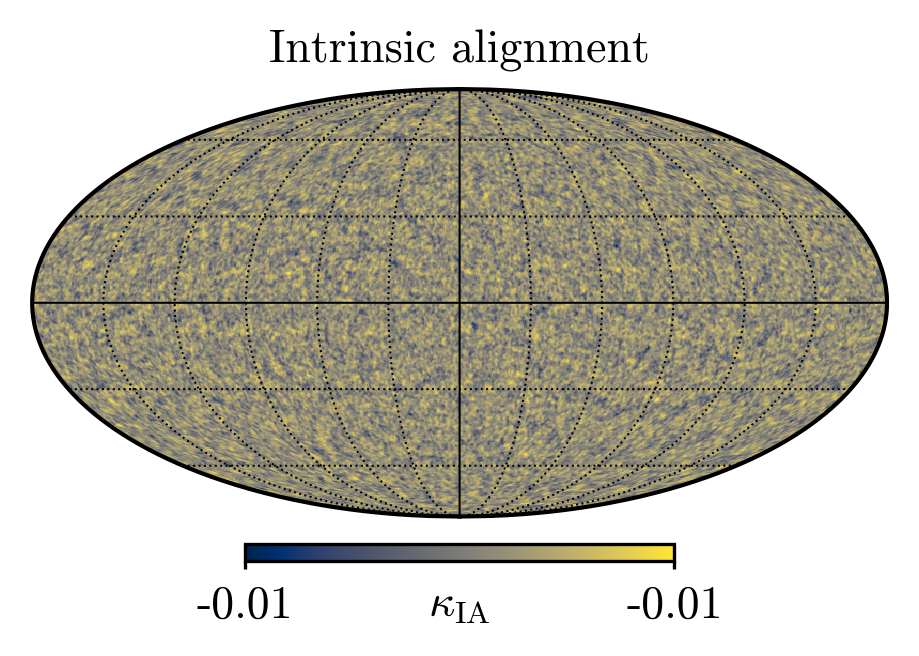}

    \caption{Example maps of the three probes and of the intrinsic alignment contamination. Upper left: \qty{21}{\cm} brightness temperature contrast from \textsc{PINOCCHIO 5888} for the frequency channel spanning \qtyrange{731.25}{732.8125}{\MHz} ($0.938 < z < 0.942$). Upper right, lower left, and lower right: \textsc{CosmoGridV1} Stage-III galaxy clustering (assuming a linear galaxy bias of unity), weak lensing convergence, and intrinsic alignment maps for the fourth tomographic bin, without baryonification.}
    \label{fig:cosmogrid_comparison}
\end{figure}

From \textsc{PINOCCHIO 5888}, we produce the \qty{21}{\cm} brightness temperature maps described in section~\ref{sec:HI simulations}. Figure~\ref{fig:cosmogrid_comparison} shows maps of the three probes that our approach makes available for a joint analysis: the \qty{21}{\cm} brightness temperature contrast in a single frequency channel, defined as $\delta T_\mathrm{b} = T_\mathrm{b}/\overline{T}_\mathrm{b} - 1$, where $\overline{T}_\mathrm{b}$ denotes the mean brightness temperature, and the Stage-III galaxy clustering and weak lensing maps from \textsc{CosmoGridV1}. In addition, it shows the corresponding \textsc{CosmoGridV1} intrinsic alignment map, which contaminates the weak lensing signal. All \textsc{CosmoGridV1} maps are shown without baryonification.
\begin{figure}
    \centering
    \includegraphics[width=0.75\textwidth]{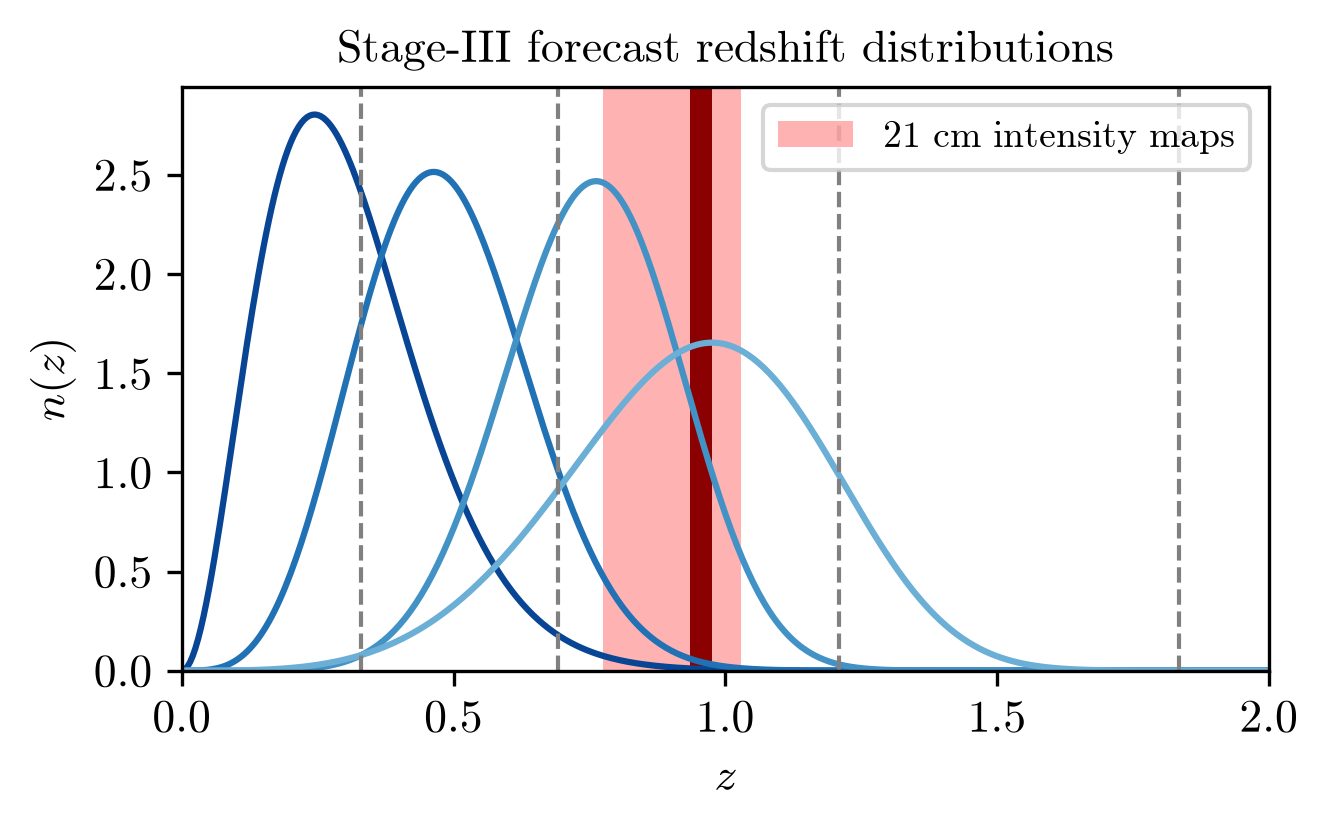}
    \caption{Galaxy redshift distributions, $n(z)$, of the four Stage-III tomographic bins used in \textsc{CosmoGridV1} (blue). The dashed grey lines mark the boundaries of the first four shell groups of the \textsc{CosmoGridV1} shell permutation scheme. The shaded red region marks the redshift range of our \qty{21}{\cm} simulation, and the dark red region marks the redshift range $0.935 < z < 0.976$ used in figure~\ref{fig:hi_vs_galaxydensity}.}
    \label{fig:nz_stage3}
\end{figure}
As described in section~\ref{sec:CosmoGrid}, the Stage-III maps of \textsc{CosmoGridV1} are projections of the particle count shells, weighted with probe-specific kernels, for four tomographic bins. Each shell group along the line of sight is taken from a different realisation of the same cosmology. Figure~\ref{fig:nz_stage3} shows the redshift distributions of the four tomographic bins together with the shell group boundaries and the redshift range of the \qty{21}{\cm} maps. Since the \qty{21}{\cm} light cone lies entirely within the third shell group, we show the \textsc{CosmoGridV1} maps from the permutation in which this shell group is taken from \texttt{run\_0000}, the realisation used for the halo augmentation. The \textsc{CosmoGridV1} and \qty{21}{\cm} maps therefore share the same large-scale structure in this redshift range. Of the four tomographic bins, we show the fourth, whose redshift distribution peaks within the redshift range of the \qty{21}{\cm} simulation. Nevertheless, no common structures can be identified by eye between the maps in figure~\ref{fig:cosmogrid_comparison} because the tomographic bins are much broader than a single frequency channel, so that the structures within the \qty{21}{\cm} redshift range make up only a small part of the projection.

\begin{figure}
    \centering

    \includegraphics[width=0.49\textwidth]{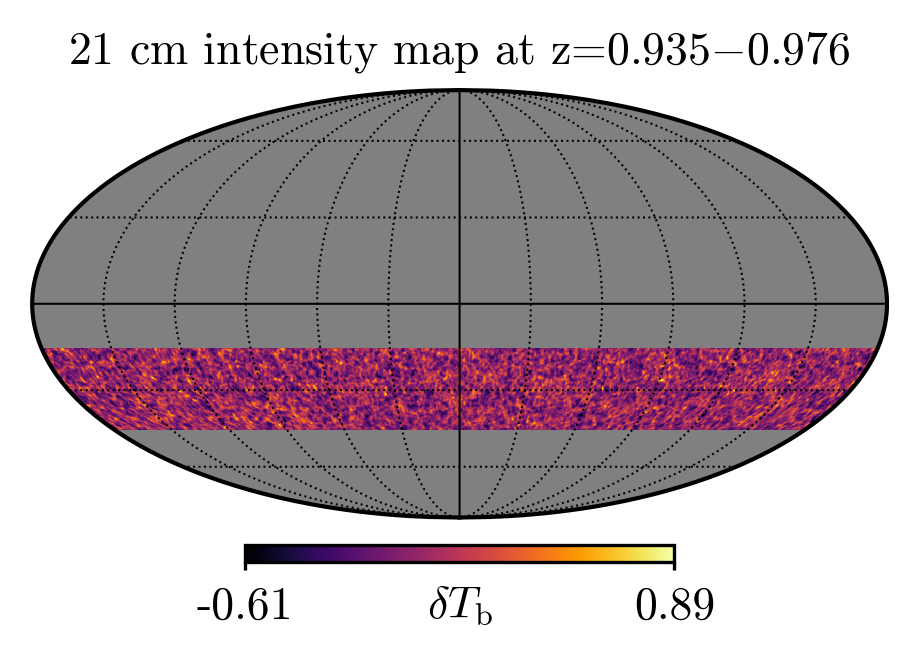}
    \hfill
    \includegraphics[width=0.49\textwidth]{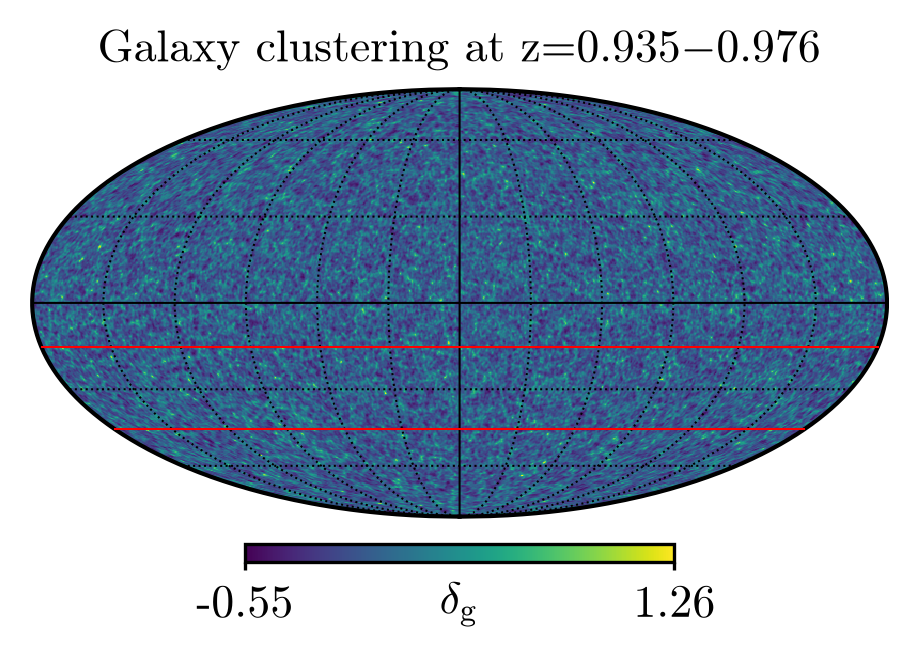}

    \vspace{0.5em}

    \includegraphics[width=1.\textwidth]{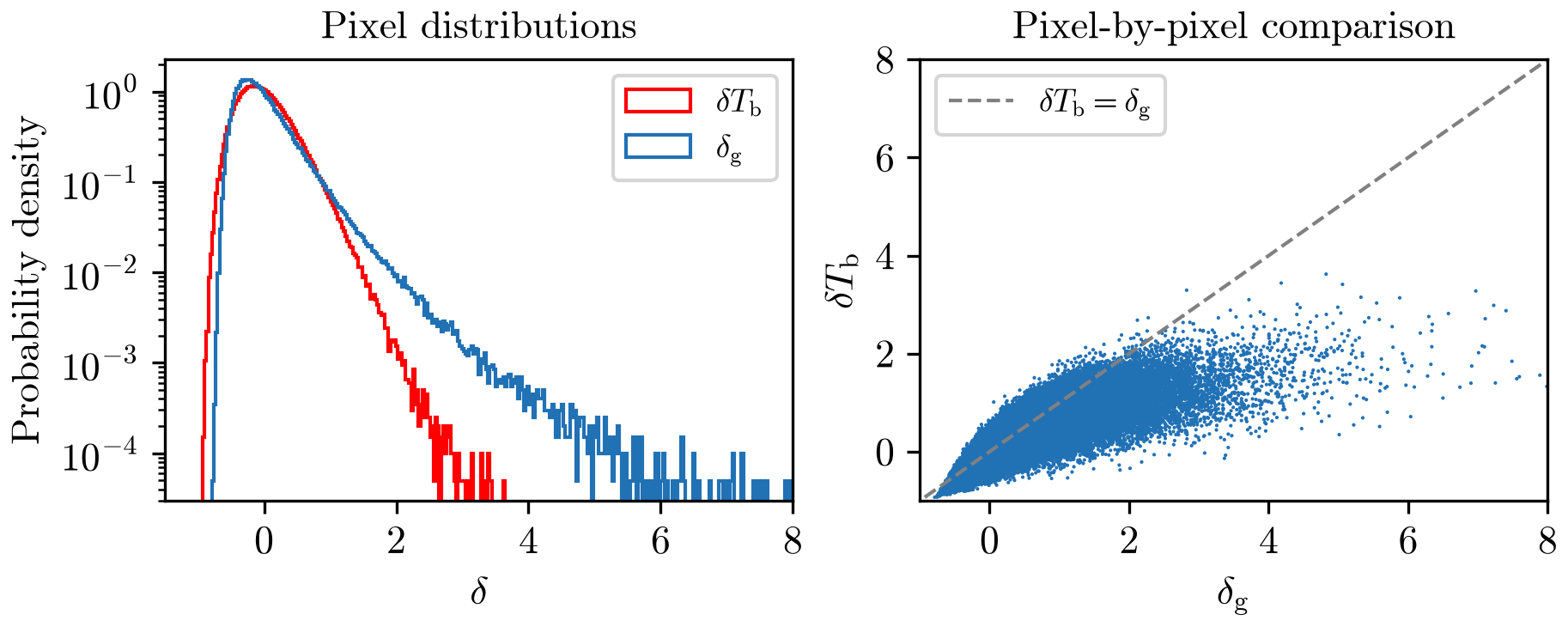}
    
    \caption{Comparison of the \qty{21}{\cm} signal from \textsc{PINOCCHIO 5888} (upper left) and the \textsc{CosmoGridV1} galaxy clustering (upper right) for the same redshift range, $0.935 < z < 0.976$. Lower left: one-point distributions of the pixel values. Lower right: pixel-by-pixel comparison, with the dashed line indicating $\delta T_\mathrm{b} = \delta_\mathrm{g}$.}
    \label{fig:hi_vs_galaxydensity}
\end{figure}

For a more direct comparison, figure~\ref{fig:hi_vs_galaxydensity} shows a \qty{21}{\cm} map and a galaxy clustering map covering the same narrow redshift range, $0.935 < z < 0.976$, highlighted by the dark red region in figure~\ref{fig:nz_stage3}. Since the \textsc{CosmoGridV1} galaxy clustering maps assume a linear galaxy bias of unity, the galaxy density contrast equals the matter density contrast obtained by projecting the particle count shells, $\delta_\mathrm{g} = \delta$. We therefore construct this galaxy clustering map directly from the single $\textit{NSIDE}=512$ particle count shell that spans this redshift range.

The same structures are clearly visible in both maps, confirming that the augmented halo field is consistent with the \textsc{CosmoGridV1} density field on the light cone as well. The lower panels of figure~\ref{fig:hi_vs_galaxydensity} show the one-point distributions of the pixel values and a pixel-by-pixel comparison of the two maps. Compared with $\delta_\mathrm{g}$, the distribution of $\delta T_\mathrm{b}$ is broader around its peak and extends further to negative values, but has a less pronounced high-density tail. The pixel-by-pixel comparison shows a clear correlation between the two maps, with $\delta T_\mathrm{b}$ increasingly suppressed relative to $\delta_\mathrm{g}$ in dense regions, in line with the weaker high-density tail. This is expected, since HI is a non-linear tracer of the matter density field with a decreasing HI-to-halo mass ratio for increasing halo mass, $M_\mathrm{HI}(M)/M \propto M^{\beta}$ with $\beta < 0$.

\section{Conclusion}
\label{sec:Conclusion}

Combining \qty{21}{\cm} intensity mapping with other cosmological probes that trace the underlying matter density field can help mitigate systematic effects and yield tighter cosmological parameter constraints than those obtained from the individual probes alone. Interpreting such combined measurements requires simulations in which all tracers are modelled on a common realisation of the matter density field. The extensive \emph{N}-body simulation suite \textsc{CosmoGridV1} provides full-sky dark matter particle count shells on the past light cone, from which maps of galaxy clustering and weak lensing, together with maps of the corresponding intrinsic alignment contamination, have been constructed. These shells can also be used to generate maps of additional cosmological observables, such as CMB lensing and the integrated Sachs--Wolfe effect, to extend the range of probes available in \textsc{CosmoGridV1}. However, its halo mass resolution of $\sim\qty{e13}{\hMsun}$ is insufficient for \qty{21}{\cm} modelling: if HI is assigned to halos through an HI--halo mass relation as described in \cite{Hitz_2025}, a significant fraction of the cosmic HI content is missed. Capturing the bulk of the HI requires halo masses down to $\sim\qty{e9}{\hMsun}$. Rerunning the \textsc{CosmoGridV1} simulation suite at this resolution with an \emph{N}-body code is computationally prohibitive. In this paper, we therefore augmented a \textsc{CosmoGridV1} simulation with low-mass halos by rerunning it at higher resolution from matched initial conditions with the approximate structure formation code \textsc{PINOCCHIO}, on which the HI simulation framework in \cite{Hitz_2025} is also based.

To this end, we developed a pipeline that generates initial conditions for \textsc{PINOCCHIO} matched to those used in the production of \textsc{CosmoGridV1}. The pipeline reproduces the linear-theory input of the original \textsc{CosmoGridV1} run and runs \textsc{PKDGRAV3}, the \emph{N}-body code behind \textsc{CosmoGridV1}, to compute the linear density contrast of cold dark matter and baryons on a grid from the same white-noise realisation. All Fourier modes resolved by the original $832^3$ grid thus have the same amplitudes and phases as in \textsc{CosmoGridV1}, while a finer grid adds small-scale power drawn from the same cosmology. Starting from these matched initial conditions, \textsc{PINOCCHIO} generates halo catalogues on the past light cone and in snapshots, as well as the halo merger histories. As a proof of concept, we applied the pipeline to the \textsc{CosmoGridV1} realisation \texttt{run\_0000} at the fiducial cosmology, both at the original resolution and at an increased resolution of $5888^3$ particles. The latter lowers the minimum halo mass from \qty{1.36e+13}{\hMsun} to \qty{2.56e+9}{\hMsun}, such that only about 1.6\% of the cosmic HI content is missed at $z=1$.

At matched resolution, \textsc{PINOCCHIO} reproduces the \textsc{CosmoGridV1} halos at the level expected from its approximate treatment of structure formation. The halo mass functions agree to within 10\% over most of the mass range, and the halo-mass-weighted power spectra agree to within 5\% for $k \lesssim 0.3\,h\,\mathrm{Mpc}^{-1}$. At increased resolution, the added low-mass halos trace the cosmic web of the original simulation, while the clustering of massive halos on large scales is preserved. However, the higher resolution comes at the cost of a deficit of massive halos relative to \textsc{CosmoGridV1} and the lower-resolution \textsc{PINOCCHIO} run, possibly caused by the fragmentation algorithm of \textsc{PINOCCHIO} splitting some massive halos into smaller ones at higher resolution. This deficit reduces the mass-weighted shot noise at $z=0$ by about 15\%, but has a negligible effect on the total HI content, since halos above the \textsc{CosmoGridV1} mass limit host only a small fraction of the total HI.

Finally, we used the augmented halo catalogue to generate \qty{21}{\cm} brightness temperature maps on the light cone. Compared with a \textsc{CosmoGridV1} galaxy clustering map over the same redshift range, the \qty{21}{\cm} map traces the same structures, with a clear pixel-by-pixel correlation and a suppressed signal in dense regions. This is expected, because the HI--halo mass relation we use makes HI a non-linear tracer of the matter density field.

These results demonstrate that \textsc{CosmoGridV1} can be augmented with the low-mass halos required for \qty{21}{\cm} intensity mapping, yielding maps that trace the same density field as the existing \textsc{CosmoGridV1} observables. This opens the way to simulation-based cross-correlation studies between \qty{21}{\cm} intensity mapping and the probes available in \textsc{CosmoGridV1}. In follow-up work, we plan to extend the halo augmentation to further realisations and cosmologies of the suite in order to establish \qty{21}{\cm} intensity mapping as an additional probe in \textsc{CosmoGridV1}. Beyond \qty{21}{\cm}, the augmented halo catalogues also make it possible to populate \textsc{CosmoGridV1} with galaxies, for example through galaxy population models that use halo occupation distributions or subhalo abundance matching. More generally, since the pipeline uses \textsc{PKDGRAV3} itself to reproduce the initial conditions, it is not restricted to \textsc{CosmoGridV1} but can be applied to any \textsc{PKDGRAV3}-based simulation. The \qty{21}{\cm} maps and other halo-based tracers can thus be generated consistently with any data product derived from such simulations, of which the \textsc{CosmoGridV1} maps shown in this work are only one example. Together, these extensions will enable a more comprehensive study of the interplay between different cosmological probes and of their combined constraining power on cosmological parameters.

\medskip

The high-resolution \textsc{PINOCCHIO} halo catalogues on the past light cone and from snapshots at $z=0$, $1$, and $2$, together with the halo merger histories and the \qty{21}{\cm} maps produced for this paper, will be made publicly available upon publication.

\newpage
\acknowledgments
This work was supported in part by grant 200021\_192243 from the Swiss National Science Foundation and by SERI as part of the SKACH consortium. This work has made use of \texttt{NumPy} \cite{numpy}, \texttt{SciPy} \cite{scipy}, \texttt{Matplotlib} \cite{matplotlib}, \texttt{HEALPix}/\texttt{healpy} \cite{HEALPix_2005, healpy}, \texttt{h5py} \cite{h5py}, \texttt{Zarr} \cite{zarr}, and \texttt{Pylians} \cite{Pylians_2018}.

\appendix

\section{Snapshot Slices at \texorpdfstring{$z=1$ and $z=2$}{z=1 and z=2}}
\label{app:Snapshot Slices}
\begin{figure}
    \centering
    \includegraphics[width=0.68\textwidth]{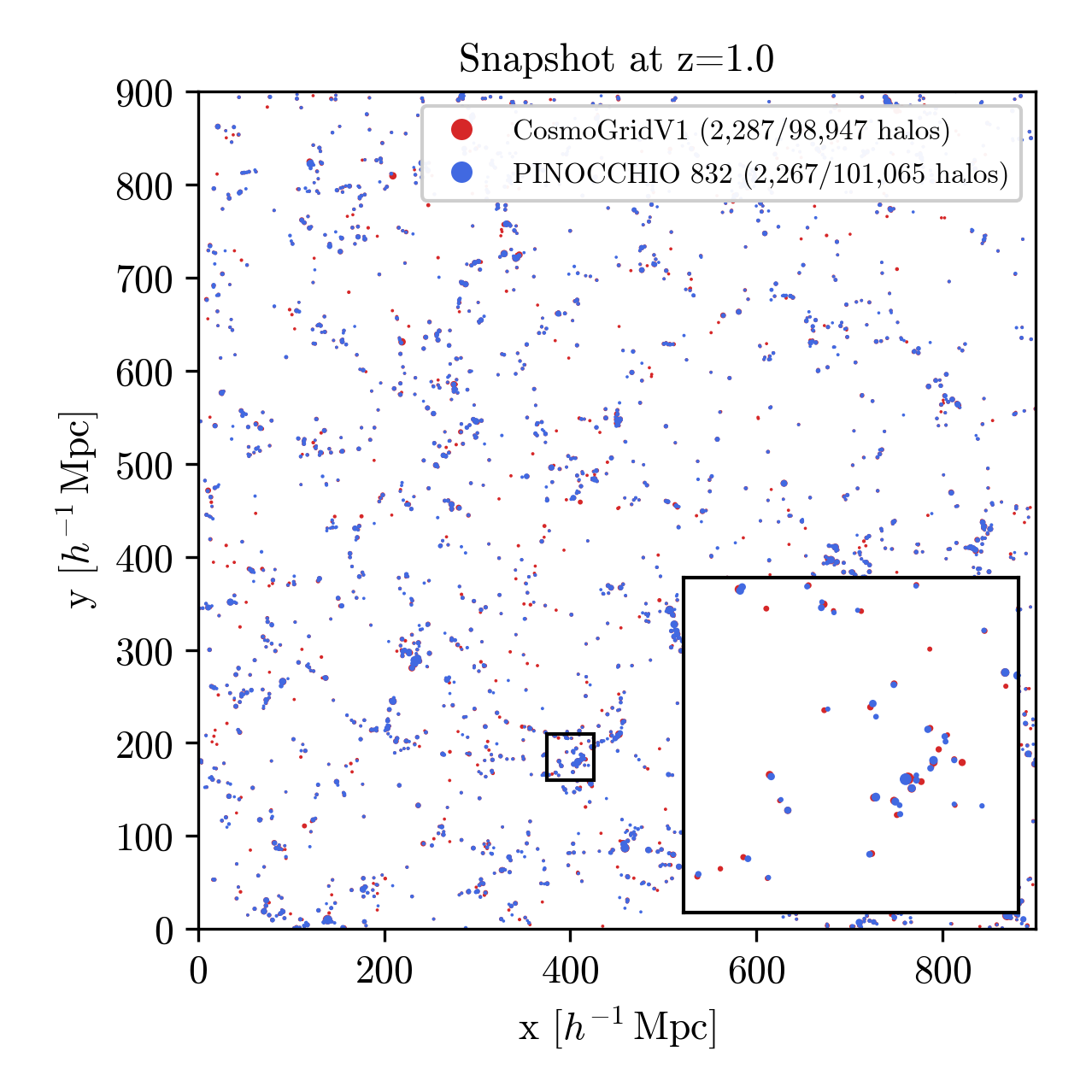}
    \includegraphics[width=0.68\textwidth]{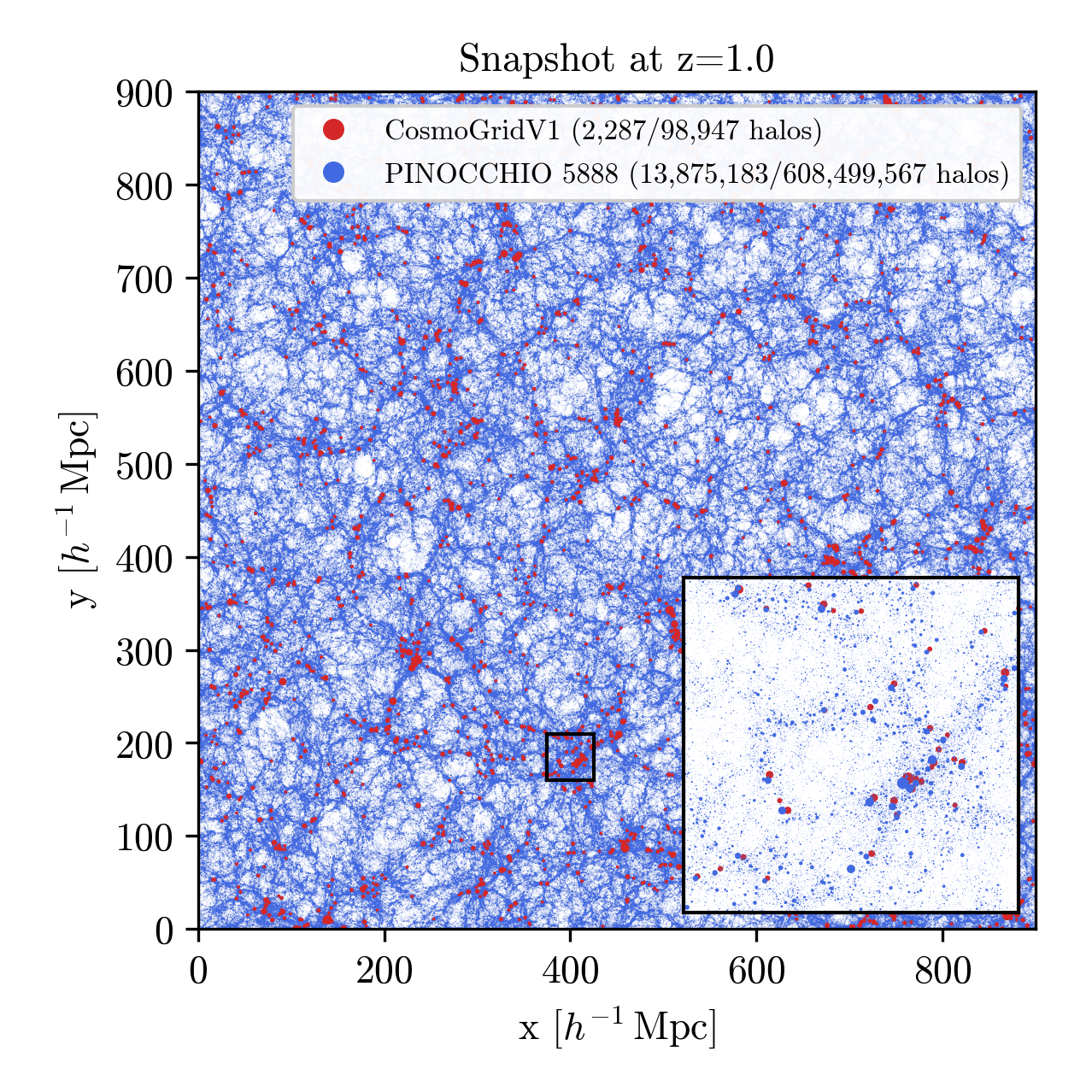}
    \caption{Halo distributions in a \qty{20}{\hMpc} slice of the simulation box at $z=1$.}
    \label{fig:halo distribution at z=1}
\end{figure}

\begin{figure}
    \centering
    \includegraphics[width=0.68\textwidth]{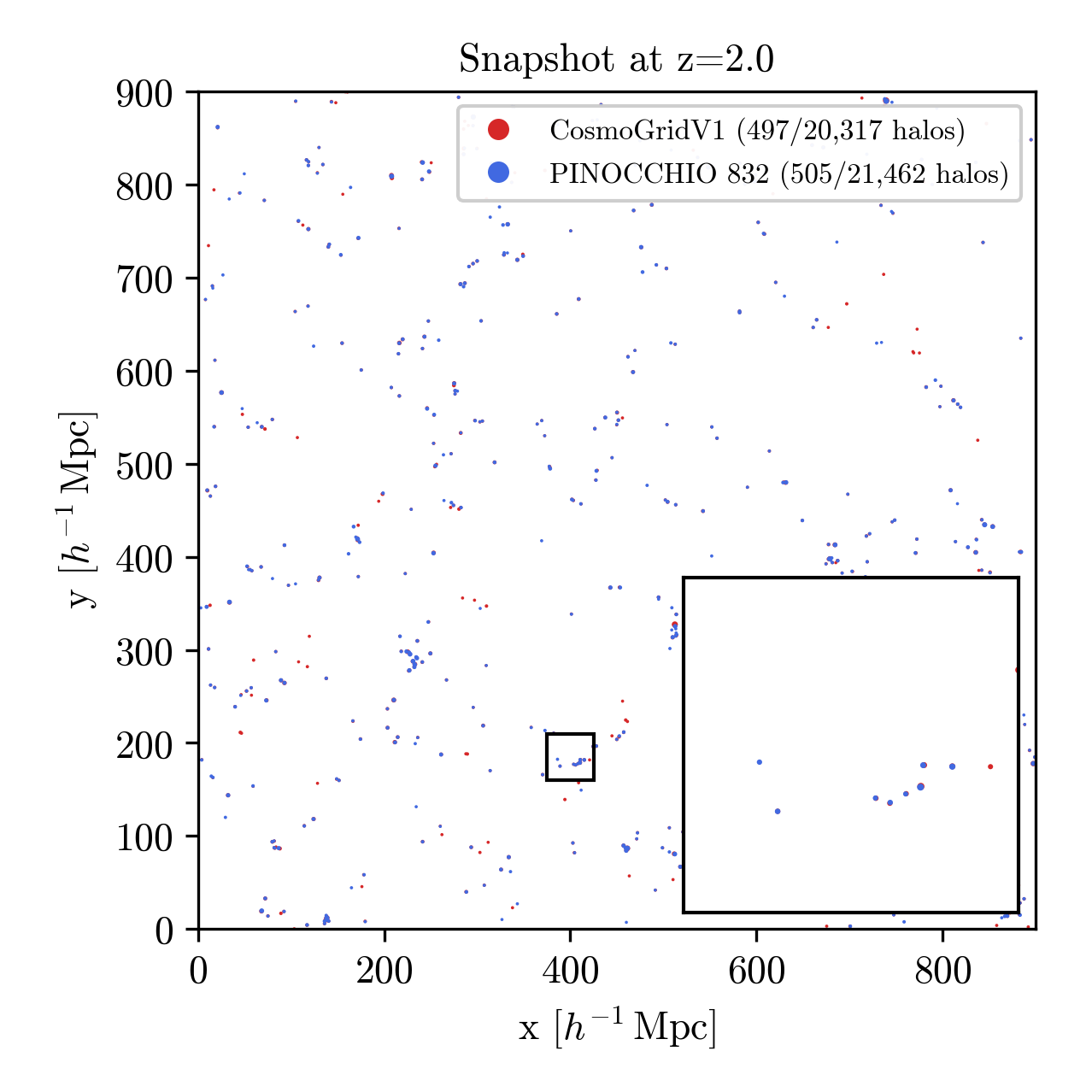}
    \includegraphics[width=0.68\textwidth]{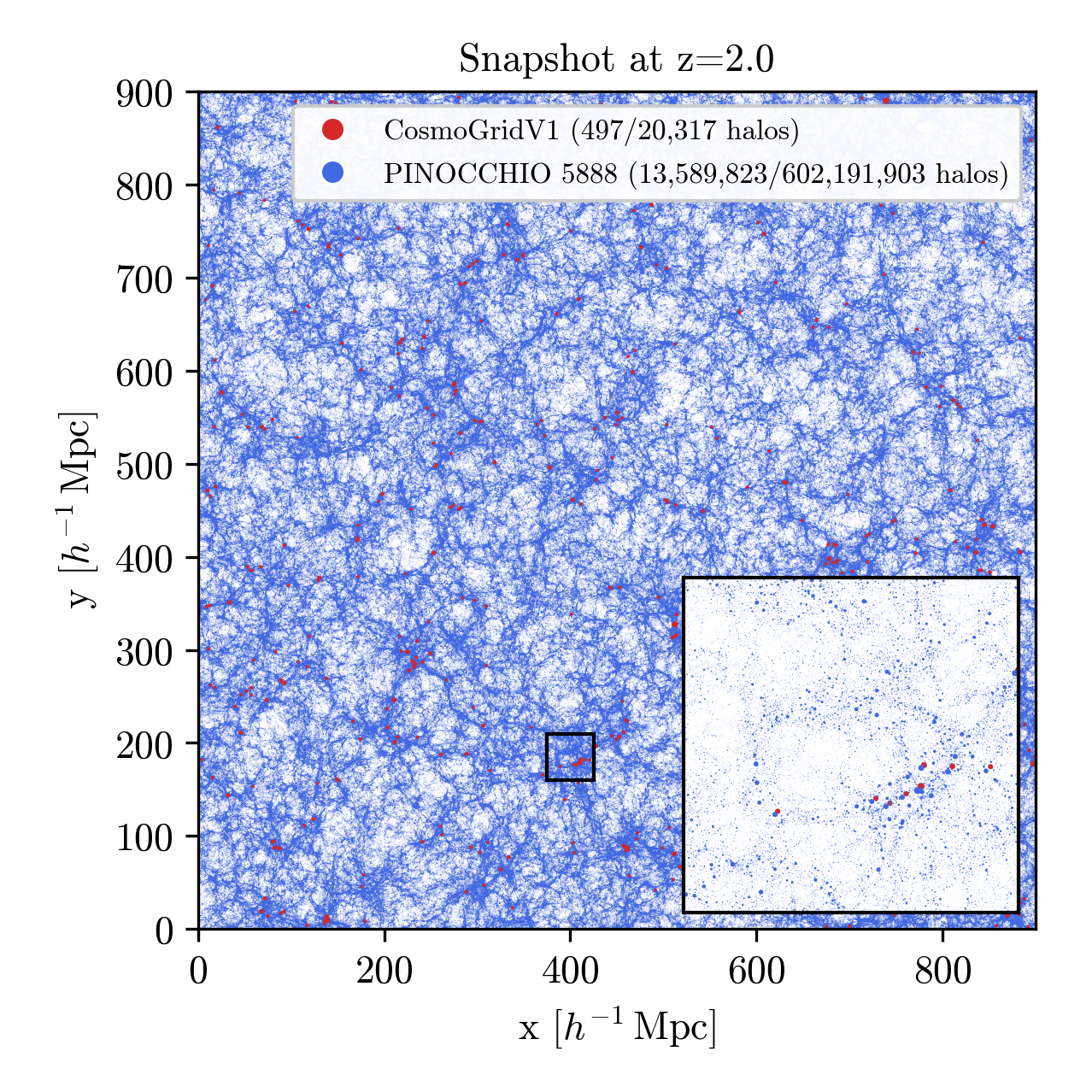}
    \caption{Halo distributions in a \qty{20}{\hMpc} slice of the simulation box at $z=2$.}
    \label{fig:halo distribution at z=2}
\end{figure}

In this appendix, we show the snapshot slices at $z=1$ and $z=2$ that complement the $z=0$ slice discussed in section~\ref{sec:Halo Catalogues}. Figures~\ref{fig:halo distribution at z=1} and~\ref{fig:halo distribution at z=2} use the same slice, zoom region, colour scheme, and marker-size normalisation as figures~\ref{fig:halo distribution 832 at z=0} and~\ref{fig:halo distribution 5888 at z=0}, so that the three redshifts can be compared directly. As at $z=0$, the upper panels compare \textsc{CosmoGridV1} with \textsc{PINOCCHIO 832}, and the lower panels show the augmented halo field of \textsc{PINOCCHIO 5888}. Towards higher redshift, both the number of halos and their masses decrease, while the halos of all three simulations continue to trace the same large-scale structure.

\newpage

\bibliographystyle{JHEP}
\bibliography{biblio.bib}






\end{document}